\documentclass[10pt]{amsart}

\newtheorem{theorem}{Theorem}[]
\newtheorem{definition}[theorem]{Definition}

\newtheorem{lemma}[theorem]{Lemma}

\usepackage{cite}
\usepackage{amsmath,amssymb,amsfonts}
\usepackage{graphicx}
\usepackage{textcomp}
\usepackage{xcolor}
\usepackage{multirow}
\usepackage{algorithmic}
\usepackage{algorithm}

\DeclareMathOperator*{\argmin}{arg\,min}
\usepackage{url}
\usepackage{pifont}
\usepackage{arydshln}
\usepackage{lipsum}

\begin{document}
\title[Smooth Indistinguishable Distributions]{Smooth Indistinguishable Distributions\\ for Differentially Private Mechanisms} 
\author[Yamamoto]{Akito Yamamoto}
\address{Human Genome Center, The Institute of Medical Science, The University of Tokyo, Tokyo, Japan, 108-8639}
\email{a-ymmt@ims.u-tokyo.ac.jp, tshibuya@hgc.jp}

\author[Shibuya]{Tetsuo Shibuya}

\begin{abstract}
With the increasing volume of information in modern society, the importance of research on privacy protection is often highlighted. In particular, the concept of differential privacy has attracted attention in both theoretical and practical aspects. However, further refinement of the fundamental differentially private mechanisms remains an important challenge. First, this study aims to deepen the basic probability distributions associated with outputs and proposes $(\epsilon,\beta)$-smooth indistinguishable distributions, a novel family of probability distributions for the unified and more flexible constructions of $\epsilon$-differentially private mechanisms. The distributions are generated based on a given $\beta$ value for both global sensitivity- and smooth sensitivity- based cases without fixing a base function, enhancing the flexibility of mechanism construction. Next, we focus on the staircase mechanism, which theoretically achieves the smallest expected amount of noise among mechanisms based on the global sensitivity with unbounded output range. However, the incorporation of smooth sensitivity into the staircase mechanism was not straightforward. In this situation, we use the proposed framework of smooth indistinguishable distributions. Specifically, we first realize that the staircase mechanism can be implemented within the smooth indistinguishable framework and propose the advanced staircase mechanism. Based on the observations, we also refine the basic smooth indistinguishable distributions. Overall, this study will be a key piece for deepening the fundamental concept of differential privacy and exploring optimal mechanisms. The Python implementation of the experiments are available at \url{https://github.com/ay0408/SID}. 
\end{abstract} 

\maketitle

\vspace{-1.3cm}

\let\thefootnote\relax
\footnote{This work was supported by JSPS KAKENHI Grant Numbers 23K28035 and 26K25526.}
\section{Introduction}

With the increasing use of personal information in modern society, the importance of privacy protection is often emphasized. In recent years, in particular, the concept of differential privacy \cite{1} has been actively researched across a broad range of fields in computer science \cite{16,9,26,10,20,27}, owing to its potential to achieve a robust balance between privacy and output accuracy in data analysis. However, the fundamental differentially private mechanisms remain insufficiently refined, leaving substantial scope for further improvement.

For scrutinizing the quality of mechanisms, investigating the probability distributions associated with the randomness of outputs (i.e., noise) is essential. The most basic and conventional choice is the Laplace distribution for global sensitivity-based mechanisms \cite{2}. Although it has played a central role, particularly in numeric query tasks, it does not enable the added noise to be tailored to individual input datasets. This issue can be addressed by $(\alpha,\beta)$-admissible distributions for smooth sensitivity-based mechanisms \cite{3}. These distributions enable more flexible constructions of differentially private mechanisms than the Laplace distribution; however, theoretical redundancies remain, the resolution of which can further improve the generality.

Therefore, this study first proposes a novel \textbf{family of probability distributions that enables the unified and even more flexible constructions of global sensitivity- and smooth sensitivity-based mechanisms for the general $d$-dimensional cases}. The key contribution is as follows:
\begin{enumerate}
\item[(I)] First, we propose one-dimensional $(\epsilon,\beta)$-smooth indistinguishable distributions. Specifically, by jointly handling the sliding and dilation properties of probability distributions, which are treated separately in the $(\alpha,\beta)$-admissible concept, the privacy loss is reduced. Furthermore, by determining the $\beta$ value prior to constructing a distribution, the flexibility of designing $\epsilon$-differentially private mechanisms increases. We then extend the formulations to propose and discuss multi-dimensional smooth indistinguishable distributions.
\end{enumerate}

Next, we focus on the staircase mechanism \cite{23,32}, which achieves higher output accuracy than the Laplace mechanism and, in particular, provides the smallest expected value of the added noise amount among global sensitivity-based mechanisms with unbounded output range \cite{30}. The most significant challenge is that, because the mechanism is based on the global sensitivity, it cannot add noise according to the input dataset; instead, excessive perturbation determined from the worst-case scenarios is often introduced. However, incorporating the smooth sensitivity concept into the staircase mechanism was not straightforward. In this regard, the proposed framework of smooth indistinguishable distributions facilitates flexible differentially private mechanism design.

Therefore, this study further proposes an advanced staircase mechanism using the smooth indistinguishable framework. The key contribution is as follows:
\begin{enumerate}
\item[(II)] We first realize that the staircase mechanism can be interpreted and implemented within the smooth indistinguishable framework. We then extend the discussion to the case using smooth sensitivity and propose an advanced staircase mechanism. We also present a formulation for computing the expected noise amount and provide a mathematical expression for determining the parameter that minimizes it. Moreover, based on the observation, we construct improved distributions that further reduce the noise amount by refining the basic smooth indistinguishable distributions. 
\end{enumerate}

The Python codes used in our experiments and additional results are available at \url{https://github.com/ay0408/SID}.

\section{Related Work}

Differential privacy has garnered significant attention, primarily as a framework for privacy protection. Its applications have been actively investigated across various fields, with specialized methods developed for machine learning \cite{6}, genomic statistical analysis \cite{7}, graph analysis \cite{8}, and other domains \cite{9,10}. This study aims to refine the basic mechanisms underlying these applications. Specifically, we focus on the current purest concept of $\epsilon$-differential privacy \cite{2}; therefore, relaxed variants \cite{11,12,13,14,15} fall outside the scope of this work.

\subsection{Probability Distributions for Differentially Private Mechanisms}

When exploring $\epsilon$-differentially private mechanisms, it is essential to examine the probability distributions associated with their outputs. As basic distributions, the Laplace distribution is used for global sensitivity-based mechanisms \cite{2}, whereas $(\alpha,\beta)$-admissible distributions are used for smooth sensitivity-based mechanisms \cite{3}. However, these distributions have been introduced without sufficient theoretical rigor and explicit optimization. Therefore, we propose a novel framework for constructing probability distributions that provides greater flexibility for both global sensitivity- and smooth sensitivity-based mechanisms. Building on this framework, in the future, we plan to extend the proposed approach to more advanced mechanisms, such as discrete \cite{24,25} and asymmetric \cite{5,17} mechanisms, bounded and unbiased mechanisms \cite{18,19}, mechanisms using the PolyPlace distribution specialized for the one-dimensional case \cite{31}, and private selection mechanisms using one-sided distributions \cite{4,21}.

\section{Preliminaries}

In this section, we review the concept of differential privacy and the basic mechanisms based on global and smooth sensitivity while clarifying the aim of this study.

\subsection{Differential Privacy}

Differential privacy \cite{1} is rooted in cryptography, and research surrounding both its theoretical and practical aspects has been actively conducted across a wide range of fields in computer science. In this study, we focus on $\epsilon$-differential privacy \cite{2}, which is currently the most foundational concept. Specifically, it probabilistically formulates an indistinguishability between neighboring datasets whose distance is $1$, as in Definition 1.

\begin{definition}
$($$\epsilon$-Differential Privacy \cite{2}$)$
\\
A randomized mechanism $M$ is $\epsilon$-differentially private if, for all neighboring datasets $x, y \in D^n$ satisfying $d(x,y) = 1$ and for any $\mathcal{S} \subset range(M)$, 
\begin{eqnarray}
\Pr[M(x) \in \mathcal{S}] \leq e^{\epsilon} \cdot \Pr[M(y) \in \mathcal{S}], \nonumber
\end{eqnarray}
where $d(x,y)$ is a distance between $x$ and $y$ (e.g., $|\{ i: x_i \neq y_i \}|$) and $D^n$ represents the set of all possible datasets containing information on $n$ elements.
\end{definition}

In the context of privacy protection, the parameter $\epsilon$ often quantifies a privacy level regarding the participation information of an individual. The fundamental approach to constructing an $\epsilon$-differentially private mechanism for a numeric query is based on the {\it sensitivity} of the query function. The prevailing notions are {\it global sensitivity} \cite{2} and {\it smooth sensitivity} \cite{3}, which are detailed as follows.

\subsubsection{Global Sensitivity}

Global sensitivity is the most fundamental concept, representing the maximum difference in output between neighboring datasets. The definition is as follows:

\begin{definition}
$($Global Sensitivity \cite{2}$)$
\\
The global sensitivity of a function $f : D^n \rightarrow \mathbb{R}^d$ is
\begin{eqnarray}
GS_f = \max_{x,y: d(x,y) = 1} ||f(x) - f(y)||_1. \nonumber
\end{eqnarray}
\end{definition}

Using $GS_f$ and $\epsilon$, an $\epsilon$-differentially private mechanism $M_{LM}$ such that
\begin{eqnarray}
M_{LM}(x) = f(x) + \frac{GS_f}{\epsilon} \cdot Z 
\end{eqnarray}
can be constructed, where $Z$ is derived from the Laplace distribution with probability density function $h$ such that $h(z) = \frac{1}{2^d} \cdot \exp\left( - ||z||_1 \right)$. This mechanism is known as the Laplace mechanism.

\subsubsection{Smooth Sensitivity}

In contrast to the global sensitivity, smooth sensitivity enables dataset-dependent noise addition. This concept builds upon local sensitivity, which is defined as follows:

\begin{definition}
$($Local Sensitivity \cite{3}$)$
\\
For a function $f: D^n \rightarrow \mathbb{R}^d$ and a dataset $x \in D^n$, the local sensitivity of $f$ at $x$ is
\begin{eqnarray}
LS_f(x) = \max_{y:d(x,y)=1} ||f(x)-f(y)||_1. \nonumber
\end{eqnarray}
\end{definition}

To satisfy $\epsilon$-differential privacy, the noise scale ratio between neighboring datasets must be suppressed; the smooth upper bound enables this. Its definition using the parameter $\beta$, which determines the ratio, is as follows:

\begin{definition}
$($$\beta$-Smooth Upper Bound on $LS_f$ \cite{3}$)$
\\
For $\beta > 0$, a function $S : D^n \rightarrow \mathbb{R}$ is a $\beta$-smooth upper bound on the local sensitivity of $f$ if it satisfies the following requirements:
\begin{eqnarray}
\forall x \in D^n: && S(x) \geq LS_f(x); \nonumber\\
\forall x,y \in D^n, d(x,y)=1: && S(x) \leq e^{\beta} \cdot S(y). \nonumber 
\end{eqnarray}
\end{definition}

The lower bound of $\beta$-smooth upper bounds is the $\beta$-smooth sensitivity, which is defined as follows:
\begin{definition}
$($$\beta$-Smooth Sensitivity \cite{3}$)$
\\
For $\beta > 0$, the $\beta$-smooth sensitivity of $f$ at $x$ is
\begin{eqnarray}
S_{f,\beta}^*(x) = \max_{y \in D^n} \left( LS_f(y) \cdot e^{-\beta \cdot d(y,x)} \right). \nonumber
\end{eqnarray}
\end{definition}

Here, note that we can also consider the case where $\beta = 0$; from Definitions 2, 3, and 5, $\forall x: S^*_{f,0}(x) = GS_f$ holds.

When constructing an $\epsilon$-differentially private mechanism using smooth sensitivity, the basic distributions for noise generation are $(\alpha, \beta)$-admissible distributions. The definition of $(\alpha, \beta)$-admissible is as follows:
\begin{definition}
$($$(\alpha, \beta)$-Admissible \cite{3}$)$
\\
A probability distribution on $\mathbb{R}^d$, given by a density function $h$, is $(\alpha, \beta)$-admissible if, for $\alpha = \alpha(\epsilon)$, $\beta = \beta(\epsilon)$, the following two conditions hold for all $\Delta \in \mathbb{R}^d$ and $\lambda \in \mathbb{R}$ satisfying $||\Delta||_1 \leq \alpha$ and $|\lambda| \leq \beta$ and for all measurable subsets $\mathcal{S} \subseteq \mathbb{R}^d$:
\begin{eqnarray}
Sliding \ Property: && \Pr_{Z \sim h} [Z \in \mathcal{S}] \leq e^{\frac{\epsilon}{2}} \cdot \Pr_{Z \sim h} [Z \in \mathcal{S} + \Delta]; \nonumber\\
Dilation \ Property: && \Pr_{Z \sim h} [Z \in \mathcal{S}] \leq e^{\frac{\epsilon}{2}} \cdot \Pr_{Z \sim h} [Z \in e^{\lambda} \cdot \mathcal{S}]. \nonumber
\end{eqnarray}
\end{definition}

For example, the $d$-dimensional product of independent copies of the distribution with density of the form $h(z) \propto \frac{1}{|z|^\gamma + \zeta}$ $(\gamma > 1, \, \zeta > 0)$ is $\left( \frac{\zeta^{\frac{1}{\gamma}} \cdot \epsilon}{2 \cdot (\gamma-1)^{\frac{\gamma-1}{\gamma}}}, \ \ \min \left( \frac{\epsilon}{2d(\gamma-1)}, \frac{\epsilon}{2d} \right) \right)$-admissible \cite{3,5}. Thereafter, an $\epsilon$-differentially private mechanism can be constructed from Lemma 7.

\begin{lemma}
$($$\epsilon$-differentially private mechanism using a smooth upper bound \cite{3}$)$
\\
Let $h$ be an $(\alpha,\beta)$-admissible noise probability density function, and set $\alpha = \alpha(\epsilon)$ and $\beta = \beta(\epsilon)$. Let $Z$ be a random variable derived from $h$. For a function $f: D^n \rightarrow \mathbb{R}^d$, let $S: D^n \rightarrow \mathbb{R}$ be a $\beta$-smooth upper bound on the local sensitivity of $f$. Thereafter, the mechanism 
\begin{eqnarray}
M(x) = f(x) + \frac{S(x)}{\alpha} \cdot Z \nonumber
\end{eqnarray}
is $\epsilon$-differentially private.
\end{lemma}

Furthermore, the privacy budget can be flexibly allocated between $\alpha$ and $\beta$, that is, $\frac{k \epsilon}{2}$ can be allocated to $\alpha$, and $\frac{(2-k) \epsilon}{2}$ to $\beta$. Specifically, Lemma 8 presents an enhanced version of the mechanism established in Lemma 7.

\begin{lemma}
$($Enhanced $\epsilon$-differentially private mechanism using a smooth upper bound \cite{4}$)$
\\
Let $h$ be an $(\alpha,\beta)$-admissible noise probability density function, and set $\alpha' = \alpha(k \epsilon)$ and $\beta' = \beta( (2-k) \epsilon)$. Let $Z$ be a random variable derived from $h$. For a function $f: D^n \rightarrow \mathbb{R}^d$, let $S: D^n \rightarrow \mathbb{R}$ be a $\beta'$-smooth upper bound on the local sensitivity of $f$. Thereafter, the mechanism
\begin{eqnarray}
M(x) = f(x) + \frac{S(x)}{\alpha'} \cdot Z 
\end{eqnarray}
is $\epsilon$-differentially private for any $k \in (0,2)$.
\end{lemma}

Here, as with the note on $\beta$-smooth sensitivity, we can consider the case where $k = 2$. In this case, $S(x)$ should be $GS_f$. For example, when employing $h$ such that $h(z) = \frac{\sqrt{2}}{\pi(z^4+1)}$, mechanism (2) becomes
\begin{eqnarray}
M(x) = f(x) + \frac{GS_f}{\frac{\epsilon}{3^{3/4}}} \cdot Z.
\end{eqnarray}
Importantly, despite both mechanisms (1) and (3) relying on $GS_f$, a clear performance discrepancy exists between them. In fact, the expected noise amount is smaller in (1). In this study, we aim to bridge this gap between global sensitivity- and smooth sensitivity-based mechanisms. Specifically, we address this by tackling the following challenges in existing smooth sensitivity-based mechanisms:
\begin{enumerate}
    \item[(i)] In $(\alpha,\beta)$-admissible distributions, the sliding and dilation properties are treated separately. However, by jointly handling them solely through $\beta$, privacy loss can be reduced.
    \item[(ii)] In the aforementioned approaches, given a noise distribution, the value of $\beta$ (and $\alpha$) is determined. By fixing $\beta$ first and then {\it creating} a distribution, differentially private mechanisms can be constructed with more flexibility.
\end{enumerate}
Overall, we propose a novel framework that enables the unified and more flexible constructions of global sensitivity- and smooth sensitivity-based mechanisms.\\

Moreover, we advance the staircase mechanism \cite{23,32}, which achieves lower expected noise amount than the Laplace mechanism.

\subsection{Staircase Mechanism}

The staircase mechanism determines the added noise based on a $d$-dimensional staircase-shaped probability distribution. Given parameter $\gamma \in [0,1]$, the probability density function $h_\gamma$ is defined as follows:
\begin{eqnarray}
h_{\gamma}(z) = \begin{cases}
    a(\gamma) \cdot e^{-k \epsilon} \ \ \ \ \ \ \, (\|z\|_1 \in [k \cdot GS_f, (k+\gamma) \cdot GS_f))\\
    a(\gamma) \cdot e^{-(k+1)\epsilon} \ \ (\|z\|_1 \in [(k+\gamma) \cdot GS_f, (k+1) \cdot GS_f))
\end{cases} \nonumber
\end{eqnarray}
for $k \in \mathbb{N}$, where $a(\gamma)$ is the normalization factor. Incidentally, when minimizing the expected noise amount, the value of $\gamma$ should be set to the following $\gamma^*$:
\begin{eqnarray}
\gamma^* = \argmin_{\gamma \in [0,1]} \int_{\mathbb{R}} \cdots \int_{\mathbb{R}} \|z\|_1 \cdot f_{\gamma}(z) \mathrm{d}z_1 \cdots \mathrm{d}z_d. \nonumber
\end{eqnarray}
Thereafter, the staircase mechanism $M_{SM}$ such that $M_{SM}(x) = f(x) + Z_{SM}$, where $Z_{SM}$ is derived from the distribution $h_{\gamma}$ can be constructed. 

What is noteworthy here is that, in fact, the staircase mechanism can also be implemented using a smooth indistinguishable distribution. That is, not only does the smooth indistinguishable framework facilitate the incorporation of smooth sensitivity into the staircase mechanism---which has been a key challenge---but the staircase mechanism will also reveal further room for improvement in basic smooth indistinguishable distributions.

\section{$(\epsilon,\beta)$-Smooth Indistinguishable Distributions}

In this section, we propose $(\epsilon,\beta)$-smooth indistinguishable distributions, a novel family of probability distributions for $\epsilon$-differentially private mechanisms. The proposed distributions are determined based on given values of $\epsilon$ and $\beta$, enabling unified constructions of both global sensitivity- and smooth sensitivity-based mechanisms. For smooth sensitivity-based mechanisms, eliminating the parameter $\alpha$ in $(\alpha,\beta)$-admissible distributions avoids redundancy.

\subsection{One-dimensional Case}

For comprehensibility, we first consider the case of one-dimensional distributions. The definition of $(\epsilon,\beta)$-smooth indistinguishable for this case is as follows:
\begin{definition}
$($$(\epsilon,\beta)$-Smooth Indistinguishable for One-dimensional Case$)$
\\
A probability distribution on $\mathbb{R}$, given by a density function $h$, is $(\epsilon,\beta)$-smooth indistinguishable, if the following conditions hold:
\begin{eqnarray}
&& \ \forall z: \ \ h(z) = e^{\epsilon'} \cdot h(e^{\beta} \cdot (|z| +1)) \ (0 \leq \beta < \epsilon')\\
&\text{and}& \ \forall z,z' \ \text{s.t.} \ |z| < |z'|: \ \ h(z) \geq h(z')
\end{eqnarray}
for a certain $\epsilon'$ determined by $\epsilon$ and $\beta$ so that the mechanism $M$ such that 
\begin{eqnarray}
M(x) = f(x) + S(x) \cdot Z,
\end{eqnarray}
where $S$ is a $\beta$-smooth upper bound on the local sensitivity of $f$ and $Z$ is derived from $h$, satisfies $\epsilon$-differential privacy. (By default, $\epsilon'$ can be set as $\epsilon - \beta$.)
\end{definition}

The first condition (4) simultaneously handles the sliding and dilation properties in Definition 3.6 using $\beta$ and $\epsilon'$, which is determined by $\epsilon$ and $\beta$. $\epsilon' > \beta$ is a condition for $\int_{-\infty}^{\infty}h(z)\mathrm{d}z$ to converge. (The details are revealed in (7).) The second condition (5) indicates that the probability of outputting a value closer to the true value is not lower. When $\epsilon' = \epsilon - \beta$ by default, mechanism (6) satisfies $\epsilon$-differential privacy as shown in Lemma 10. 

\begin{lemma}
When $\epsilon' = \epsilon - \beta$, mechanism (6) satisfies $\epsilon$-differential privacy.
\end{lemma}

\begin{proof}
\begin{eqnarray}
\Pr[M(x) = t] \hspace{-0.2cm} &=& \hspace{-0.2cm} \Pr\left[ z = \frac{t-f(x)}{S(x)} \right] = h\left( \frac{t-f(x)}{S(x)} \right) \cdot \frac{\mathrm{d}t}{S(x)} \hspace{-0.2cm} \nonumber\\
&=& \hspace{-0.2cm} e^{\epsilon'} \cdot h\left( e^{\beta} \cdot \frac{|t-f(x)| + S(x)}{S(x)} \right) \cdot \frac{\mathrm{d}t}{S(x)} \nonumber\\
\hspace{-0.2cm} &\leq& \hspace{-0.2cm} e^{\epsilon'} \cdot h\left( \frac{t-f(y)}{S(y)} \right) \cdot \frac{\mathrm{d}t}{S(x)} \nonumber\\
\biggl[ \because \frac{|t-f(y)|}{S(y)} \hspace{-0.2cm} &=& \hspace{-0.2cm} \frac{S(x)}{S(y)} \cdot \frac{|t-f(y)|}{S(x)} \leq e^{\beta} \cdot \frac{|t-f(x)|+S(x)}{S(x)} \biggr] \nonumber\\
\hspace{-0.2cm} &\leq& \hspace{-0.2cm} e^{\epsilon' + \beta} \cdot h\left( \frac{t-f(y)}{S(y)} \right) \cdot \frac{\mathrm{d}t}{S(y)} \ \ \left[ \because \frac{S(y)}{S(x)} \leq e^{\beta} \right] \nonumber\\
\hspace{-0.2cm} &=& \hspace{-0.2cm} e^{\epsilon' + \beta} \cdot \Pr\left[ M(y) = t \right]. \nonumber
\end{eqnarray}
\end{proof}
More tightly, $\max\left(\epsilon', \, \ln\left( \max_z \frac{h(z)}{h(z+1)} \right) + \beta \right)$-differential privacy is satisfied as shown in Theorem 11.

\begin{theorem}
Mechanism (6) satisfies
\begin{eqnarray}
\max\left(\epsilon', \, \ln\left( \max_z \frac{h(z)}{h(z+1)} \right) + \beta \right)\hspace{-0.07cm}\text{-differential privacy}. \nonumber
\end{eqnarray}
\end{theorem}

\begin{proof}
(I) When $S(x) \geq S(y)$:
\begin{eqnarray}
\Pr[M(x) = t] \hspace{-0.2cm} &=& \hspace{-0.2cm} h\left( \frac{t-f(x)}{S(x)} \right) \cdot \frac{\mathrm{d}t}{S(x)} \leq e^{\epsilon'} \cdot h\left( \frac{t-f(y)}{S(y)} \right) \cdot \frac{\mathrm{d}t}{S(x)} \nonumber\\
\hspace{-0.2cm} &\leq& \hspace{-0.2cm} e^{\epsilon'} \cdot h\left( \frac{t-f(y)}{S(y)} \right) \cdot \frac{\mathrm{d}t}{S(y)} \ \ \left[ \because \frac{S(y)}{S(x)} \leq 1 \right] \nonumber\\
\hspace{-0.2cm} &=& \hspace{-0.2cm} e^{\epsilon'} \cdot \Pr[M(y) = t]. \nonumber
\end{eqnarray}
(II) When $S(x) < S(y)$:
\begin{eqnarray}
\Pr[M(x) = t] \hspace{-0.2cm} &=& \hspace{-0.2cm} h\left( \frac{t-f(x)}{S(x)} \right) \cdot \frac{\mathrm{d}t}{S(x)} \nonumber\\
\hspace{-0.2cm} &\leq& \hspace{-0.2cm} h\left( \frac{t-f(x)}{S(y)} \right) \cdot \frac{\mathrm{d}t}{S(x)} \ \ \left[ \because \frac{|t-f(x)|}{S(y)} < \frac{|t-f(x)|}{S(x)} \right] \nonumber\\
\hspace{-0.2cm} &\leq& \hspace{-0.2cm} \left( \max_z \frac{h(z)}{h(z+1)} \right) \cdot h\left( \frac{|t-f(x)|+S(y)}{S(y)} \right) \cdot \frac{\mathrm{d}t}{S(x)} \nonumber\\
\hspace{-0.2cm} &\leq& \hspace{-0.2cm} \left( \max_z \frac{h(z)}{h(z+1)} \right) \cdot h\left( \frac{t-f(y)}{S(y)} \right) \cdot \frac{\mathrm{d}t}{ S(x)} \nonumber\\
\hspace{-0.2cm} &\leq& \hspace{-0.2cm} \left( \max_z \frac{h(z)}{h(z+1)} \right) \cdot e^{\beta} \cdot h\left( \frac{t-f(y)}{S(y)} \right) \cdot \frac{\mathrm{d}t}{S(y)} \ \ \left[ \because \frac{S(y)}{S(x)} \leq e^{\beta} \right] \nonumber\\
\hspace{-0.2cm} &=& \hspace{-0.2cm} \left( \max_z \frac{h(z)}{h(z+1)} \right) \cdot e^{\beta} \cdot \Pr[M(y) = t]. \nonumber
\end{eqnarray}
\end{proof}

We next present the construction method for $(\epsilon,\beta)$-smooth indistinguishable distributions.

\begin{figure}[htbt]
  \centering
  \includegraphics[width=8.0cm]{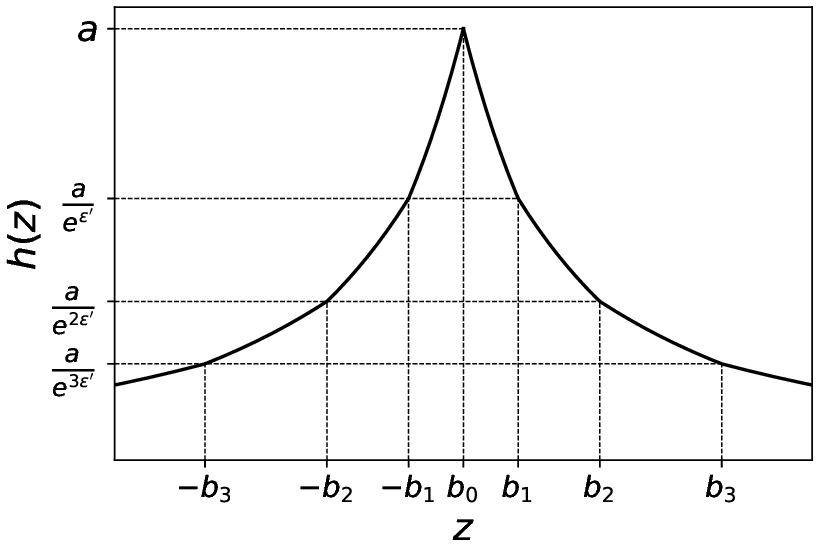}
  \vspace{-0.4cm}
  \caption{Image diagram of a one-dimensional $(\epsilon,\beta)$-smooth indistinguishable distribution based on an exponential function.}
  \label{fig1}
  \vspace{-0.2cm}
\end{figure}

From condition (4), once the values of $h(z)$ $(0 \leq z < e^{\beta})$ are determined, the other values are automatically determined. As a first example, we consider the case where $h$ is an exponential function in the range $0 \leq z < e^{\beta}$. When we let $h(0) = a$ $(>0)$, $h(e^{\beta})$ is $\frac{a}{e^{\epsilon'}}$; therefore, $h(z)$ $(0 \leq |z| < e^{\beta})$ should be represented as $a \cdot \exp\left( - \frac{\epsilon'}{e^{\beta}} \cdot |z| \right)$. Based on this, $h(z)$ $(e^{\beta} \leq |z| < e^{\beta}+1)$ is $a \cdot \frac{1}{e^{\epsilon'}} \cdot \exp\left( - \frac{\epsilon'}{e^{2\beta}} \cdot (|z| - e^{\beta}) \right)$. Continuing this process, we obtain $h$ as follows:
\begin{eqnarray}
h(z) = a \cdot \frac{1}{e^{\epsilon' \cdot k}} \cdot \exp\left( - \frac{\epsilon'}{e^{\beta \cdot (k+1)}} \cdot (|z|-b_k) \right) \ \ \ (b_k \leq |z| < b_{k+1}), \nonumber\\
\text{where} \ b_k = \begin{cases}
    \frac{e^{\beta}}{e^{\beta}-1} \cdot (e^{\beta \cdot k} - 1) \ \ \ (\beta \neq 0) \\
    k \ \ \ \ \ \ \ \ \ \ \ \ \ \ \ \ \ \ \ \ \ \ \, (\beta = 0)
\end{cases} \ \ (k = 0, 1, 2, \dots ). \hspace{0.7cm}  \nonumber
\end{eqnarray}
Here, to make $\int_{-\infty}^{\infty} h(z) \mathrm{d}z$ equal to $1$, $a$ is set to $\frac{\epsilon' \cdot (e^{\epsilon'-\beta}-1)}{2 \cdot (e^{\epsilon'} - 1)}$. Incidentally, $b_k$ is obtained from $b_{k+1} = e^{\beta} \cdot (b_k + 1)$ and $b_0 = 0$. Note that when $\beta = 0$, $h(z)$ becomes $\frac{\epsilon}{2} \cdot \exp\left( - \epsilon \cdot |z| \right)$; therefore, mechanism (6) is identical to the Laplace mechanism. In addition, because $\ln\left( \max_z \frac{h(z)}{h(z+1)} \right)$ is $\frac{\epsilon'}{e^{\beta}}$, $\epsilon'$ can be set to $\min\left(\epsilon, \, e^{\beta} \cdot (\epsilon - \beta) \right)$ from Theorem 11. Consequently, the $(\epsilon,\beta)$-smooth indistinguishable distribution for this case is constructed as shown in Figure \ref{fig1}.

To generalize the aforementioned discussion, we consider the case where $h(z)$ is expressed as $a \cdot g(z)$ $(a > 0)$ using a certain function $g$. (Note that $g(z) \leq 1$ for all $z$.) Because of condition (4), the following equality holds:
\begin{eqnarray}
h(z) = a \cdot \frac{1}{e^{\epsilon' \cdot k}} \cdot g\left( \frac{|z|-b_k}{e^{\beta \cdot k}} \right) \ \ (b_k \leq |z| < b_{k+1}). \nonumber
\end{eqnarray}
Because
\begin{eqnarray}
\int_{b_k}^{b_{k+1}} h(z) \mathrm{d}z = a \cdot \frac{1}{e^{\epsilon' \cdot k}} \cdot \int_{b_k}^{b_{k+1}} g\left( \frac{z-b_k}{e^{\beta \cdot k}} \right) \mathrm{d}z = a \cdot \frac{1}{e^{(\epsilon' - \beta) \cdot k}} \cdot \int_0^{e^{\beta}} g(z) \mathrm{d}z, \nonumber
\end{eqnarray}
\begin{eqnarray}
\hspace{0.7cm} \int_{-\infty}^{\infty} h(z) \mathrm{d}z = 2a \cdot \int_0^{e^{\beta}} g(z) \mathrm{d}z \cdot \sum_{k=0}^{\infty} \frac{1}{e^{(\epsilon' - \beta) \cdot k}} = 2a \cdot \int_0^{e^{\beta}} g(z) \mathrm{d}z \cdot \frac{e^{\epsilon' - \beta}}{e^{\epsilon' - \beta} - 1} \ \ [\because \epsilon' > \beta]. 
\end{eqnarray}
Therefore, $a$ should be set to $\frac{e^{\epsilon' - \beta} - 1}{2 \cdot e^{\epsilon' - \beta}} \cdot \frac{1}{\int_0^{e^{\beta}}g(z) \mathrm{d}z}$. Furthermore, regarding the setting of $\epsilon'$, we establish Lemma 12.

\begin{lemma}
When $h(z)$ is expressed as $a \cdot g(z)$, 
\begin{eqnarray}
\max_z \frac{h(z)}{h(z+1)} = \max\left( \max_{0 \leq z < e^{\beta}-1} \frac{g(z)}{g(z+1)}, \, \max_{e^{\beta}-1 \leq z < e^{\beta}} \frac{g(z)}{\frac{1}{e^{\epsilon'}} \cdot g\left( \frac{z+1-e^{\beta}}{e^{\beta}} \right)} \right). \nonumber
\end{eqnarray}
\end{lemma}

\begin{proof}
(I) When $b_k \leq z < z+1 < b_{k+1}$: Because $\frac{z-b_k}{e^{\beta \cdot k}} \geq 0$, $\frac{z - b_{k+1}}{e^{\beta \cdot k}} < \frac{b_{k+1} - b_k}{e^{\beta \cdot k}} = e^{\beta}$, and $\frac{1}{e^{\beta \cdot k}} \leq 1$, 
\begin{eqnarray}
\frac{h(z)}{h(z+1)} = \frac{g\left( \frac{z-b_k}{e^{\beta \cdot k}} \right)}{g\left( \frac{z-b_k+1}{e^{\beta \cdot k}} \right)} \leq \max_{0 \leq z < e^{\beta} - 1} \frac{g(z)}{g(z+1)}. \nonumber
\end{eqnarray}

(II) When $z < b_{k+1} \leq z+1$: Because $\frac{z-b_k}{e^{\beta \cdot k}} < \frac{b_{k+1} - b_k}{e^{\beta \cdot k}} = e^{\beta}$, $e^{\beta} + \frac{z-b_{k+1}+1}{e^{\beta \cdot k}} \geq e^{\beta}$, and $e^{\beta} + \frac{z-b_{k+1}+1}{e^{\beta \cdot k}} - \frac{z-b_k}{e^{\beta \cdot k}} = \frac{e^{\beta \cdot (k+1) + 1 - b_{k+1} + b_k}}{e^{\beta \cdot k}} = \frac{1}{e^{\beta \cdot k}} \leq 1$,
\begin{eqnarray}
\frac{h(z)}{h(z+1)} = \frac{g\left( \frac{z-b_k}{e^{\beta \cdot k}} \right)}{g\left( e^{\beta} + \frac{z-b_{k+1}+1}{e^{\beta \cdot k}} \right)} \leq \max_{e^{\beta}-1 \leq z < e^{\beta}} \frac{g(z)}{g(z+1)} = \max_{e^{\beta}-1 \leq z < e^{\beta}} \frac{g(z)}{\frac{1}{e^{\epsilon'}} \cdot g\left( \frac{z+1-e^{\beta}}{e^{\beta}} \right)}. \nonumber
\end{eqnarray}
\end{proof}

Based on Lemma 12 and Theorem 11, $\epsilon'$ can be determined using $\epsilon$ and $\beta$.

In Section 4.3, for reference, we compare the expected noise amount of mechanism (6) with that of existing basic mechanisms (such as the Laplace mechanism and those using $(\alpha, \beta)$-admissible distributions). As preparation for this comparison, we now theoretically derive the value of $\mathbb{E}[|Z|]$. Because
\begin{eqnarray}
\int_{b_k}^{b_{k+1}} z \cdot h(z) \mathrm{d}z 
\hspace{-0.2cm} &=& \hspace{-0.2cm} a \cdot \frac{1}{e^{(\epsilon'-\beta) \cdot k}} \cdot \int_0^{e^{\beta}} (e^{\beta \cdot k} \cdot z + b_k) \cdot g(z) \mathrm{d}z \nonumber\\
\hspace{-0.2cm} &=& \hspace{-0.2cm} \frac{e^{\epsilon' - \beta} - 1}{2 \cdot e^{(\epsilon' - \beta) \cdot (k+1)}} \cdot \left( b_k + \frac{1}{e^{\beta}} \cdot \frac{\int_0^{e^{\beta}} z \cdot g(z) \mathrm{d}z}{\int_0^{e^{\beta}} g(z) \mathrm{d}z} \cdot e^{\beta \cdot (k+1)} \right), \nonumber
\end{eqnarray}

\begin{eqnarray}
\mathbb{E}[|Z|] 
= \frac{1}{e^{\epsilon' - 2 \beta} - 1} + \frac{e^{\epsilon' - \beta} - 1}{e^{\epsilon' - 2\beta}-1} \cdot \frac{1}{e^\beta} \cdot \frac{\int_0^{e^{\beta}} z \cdot g(z) \mathrm{d}z}{\int_0^{e^{\beta}} g(z) \mathrm{d}z} 
\end{eqnarray}
in both cases where $\beta > 0$ and $\beta = 0$. From (8), the expected noise amount converges when (and only when) $\epsilon' > 2 \beta$. In this study, we select representative basic functions as the function $g$ and evaluate them in Section 5. However, determining the truly ``optimal'' $g$ (e.g., one that minimizes the value in (8)) remains a future challenge. 

\subsection{Multi-dimensional Case}

Now we consider the case of (general) multi-dimensional distributions. The definition of $(\epsilon,\beta)$-smooth indistinguishable for this case is given as follows:
\begin{definition}
$($$(\epsilon,\beta)$-Smooth Indistinguishable for Multi-dimensional Case$)$
\\
A probability distribution on $\mathbb{R}^d$, given by a density function $h$, is $(\epsilon,\beta)$-smooth indistinguishable, if the following conditions hold:
\begin{eqnarray}
\hspace{-0.4cm} && \ \forall z,z' \ \text{s.t.} \ ||z||_1 + 1 = ||z'||_1: \ \ h(z) = e^{\epsilon'} \cdot h(e^{\beta} \cdot z') \ \  (0 \leq \beta \cdot d < \epsilon')\\
\hspace{-0.4cm} &\text{and}& \ \forall z,z' \ \text{s.t.} \ ||z||_1 < ||z'||_1: \ \ h(z) \geq h(z')
\end{eqnarray}
for a certain $\epsilon'$ determined by $\epsilon$ and $\beta$ so that the mechanism $M$ such that 
\begin{eqnarray}
M(x) = f(x) + S(x) \cdot Z,
\end{eqnarray}
where $S$ is a $\beta$-smooth upper bound on the local sensitivity of $f$ and $Z$ is derived from $h$, satisfies $\epsilon$-differential privacy. (By default, $\epsilon'$ can be set as $\epsilon - \beta \cdot d$.)
\end{definition}

Conditions (9) and (10) correspond to conditions (4) and (5) in the one-dimensional case, respectively. When $\epsilon' = \epsilon - \beta \cdot d$ by default, mechanism (11) satisfies $\epsilon$-differential privacy as demonstrated in Lemma 14.

\begin{lemma}
When $\epsilon' = \epsilon - \beta \cdot d$, mechanism (11) satisfies $\epsilon$-differential privacy.
\end{lemma}

\begin{proof}
\begin{eqnarray}
\hspace{-0.2cm} && \hspace{-0.2cm} \Pr[M(x) = t] = \Pr\left[ (z_1, z_2, \cdots, z_d) = \left( \frac{t_1 - f(x)_1}{S(x)}, \frac{t_2 - f(x)_2}{S(x)}, \cdots, \frac{t_d - f(x)_d}{S(x)} \right) \right] \nonumber\\
\hspace{-0.2cm} &=& \hspace{-0.2cm} h\left( \left( \frac{t_1 -f(x)_1}{S(x)}, \frac{t_2 - f(x)_2}{S(x)}, \cdots, \frac{t_d - f(x)_d}{S(x)} \right) \right) \cdot \frac{1}{(S(x))^d} \mathrm{d}t_1 \mathrm{d}t_2 \cdots \mathrm{d}t_d \nonumber
\end{eqnarray}
\begin{eqnarray}
\hspace{-0.2cm} &=& \hspace{-0.2cm} e^{\epsilon'} \cdot h\left( e^{\beta} \cdot \left( \frac{|t_1 - f(x)_1| + S(x)}{S(x)}, \frac{t_2 - f(x)_2}{S(x)}, \cdots, \frac{t_d - f(x)_d}{S(x)} \right) \right) \cdot \frac{1}{(S(x))^d} \mathrm{d}t_1 \mathrm{d}t_2 \cdots \mathrm{d}t_d \nonumber\\
\hspace{-0.2cm} &\leq& \hspace{-0.2cm} e^{\epsilon'} \cdot h\left( \left( \frac{t_1 - f(y)_1}{S(y)}, \frac{t_2 - f(y)_2}{S(y)}, \cdots, \frac{t_d - f(y)_d}{S(y)} \right) \right) \cdot \frac{1}{(S(x))^d} \mathrm{d}t_1 \mathrm{d}t_2 \cdots \mathrm{d}t_d \nonumber\\
\hspace{-0.4cm} && \hspace{-0.7cm} \Biggl(\text{Because} \ \ \frac{1}{S(y)} \cdot \sum_{i=1}^d |t_i - f(y)_i| = \frac{S(x)}{S(y)} \cdot \frac{1}{S(x)} \cdot \sum_{i=1}^d |t_i - f(y)_i| \nonumber\\
\hspace{-0.4cm} && \hspace{4.5cm} \leq e^{\beta} \cdot \frac{1}{S(x)} \cdot \left( S(x) + \sum_{i=1}^d |t_i - f(x)_i| \right). \nonumber\\
\biggl[ \hspace{-0.3cm} &\because& \hspace{-0.3cm} S(x) + \sum_{i=1}^d |t_i - f(x)_i| - \sum_{i=1}^d |t_i - f(y)_i| \geq S(x) - \sum_{i=1}^d |f(y)_i - f(x)_i| \geq 0 \biggr] \Biggr) \nonumber\\
\hspace{-0.2cm} &\leq& \hspace{-0.2cm} e^{\epsilon' + \beta \cdot d} \cdot h\left( \left( \frac{t_1 - f(y)_1}{S(y)}, \frac{t_2 - f(y)_2}{S(y)}, \cdots, \frac{t_d - f(y)_d}{S(y)} \right) \right) \cdot \frac{1}{(S(y))^d} \mathrm{d}t_1 \mathrm{d}t_2 \cdots \mathrm{d}t_d \nonumber\\
\hspace{-0.2cm} &=& \hspace{-0.2cm} e^{\epsilon' + \beta \cdot d} \cdot \Pr[M(y) = t]. \nonumber
\end{eqnarray}
\end{proof}

More tightly, $\max\left( \epsilon', \, \ln\left( \max_{z,z': \, ||z||_1 + 1 = ||z'||_1} \frac{h(z)}{h(z')} \right) + \beta \cdot d \right)$- differential privacy is satisfied as shown in Theorem 15.

\begin{theorem}
Mechanism (11) satisfies
\begin{eqnarray}
\max\left( \epsilon', \, \ln\left( \max_{z,z': \, ||z||_1 + 1 = ||z'||_1} \frac{h(z)}{h(z')} \right) + \beta \cdot d \right)\hspace{-0.07cm}\text{-differential privacy}. \nonumber
\end{eqnarray}
\end{theorem}

\begin{proof}
(I) When $S(x) \geq S(y)$:
\begin{eqnarray}
\hspace{-0.2cm} && \hspace{-0.2cm} \Pr[M(x) = t] \nonumber\\
\hspace{-0.2cm} &=& \hspace{-0.2cm} h\left( \left( \frac{t_1 -f(x)_1}{S(x)}, \frac{t_2 - f(x)_2}{S(x)}, \cdots, \frac{t_d - f(x)_d}{S(x)} \right) \right) \cdot \frac{1}{(S(x))^d} \mathrm{d}t_1 \mathrm{d}t_2 \cdots \mathrm{d}t_d \nonumber\\
\hspace{-0.2cm} &=& \hspace{-0.2cm} e^{\epsilon'} \cdot h\left( e^{\beta} \cdot \left( \frac{|t_1 - f(x)_1| + S(x)}{S(x)}, \frac{t_2 - f(x)_2}{S(x)}, \cdots, \frac{t_d - f(x)_d}{S(x)} \right) \right) \cdot \frac{1}{(S(x))^d} \mathrm{d}t_1 \mathrm{d}t_2 \cdots \mathrm{d}t_d \nonumber\\
\hspace{-0.2cm} &\leq& \hspace{-0.2cm} e^{\epsilon'} \cdot h\left( \left( \frac{t_1 - f(y)_1}{S(y)}, \frac{t_2 - f(y)_2}{S(y)}, \cdots, \frac{t_d - f(y)_d}{S(y)} \right) \right) \frac{1}{(S(x))^d} \mathrm{d}t_1 \mathrm{d}t_2 \cdots \mathrm{d}t_d \nonumber\\
\hspace{-0.2cm} &\leq& \hspace{-0.2cm} e^{\epsilon'} \cdot h\left( \left( \frac{t_1 - f(y)_1}{S(y)}, \frac{t_2 - f(y)_2}{S(y)}, \cdots, \frac{t_d - f(y)_d}{S(y)} \right) \right) \cdot \frac{1}{(S(y))^d} \mathrm{d}t_1 \mathrm{d}t_2 \cdots \mathrm{d}t_d \nonumber\\
\biggl[ \hspace{-0.3cm} &\because& \hspace{-0.3cm} \frac{S(y)}{S(x)} \leq 1 \biggr] \nonumber\\
\hspace{-0.2cm} &=& \hspace{-0.2cm} e^{\epsilon'} \cdot \Pr[M(y) = t]. \nonumber
\end{eqnarray}

(II) When $S(x) < S(y)$:
\begin{eqnarray}
\hspace{-0.2cm} && \hspace{-0.2cm} \Pr[M(x) = t] \nonumber\\
\hspace{-0.2cm} &=& \hspace{-0.2cm} h\left( \left( \frac{t_1 -f(x)_1}{S(x)}, \frac{t_2 - f(x)_2}{S(x)}, \cdots, \frac{t_d - f(x)_d}{S(x)} \right) \right) \cdot \frac{1}{(S(x))^d} \mathrm{d}t_1 \mathrm{d}t_2 \cdots \mathrm{d}t_d \nonumber\\
\hspace{-0.2cm} &\leq& \hspace{-0.2cm} h\left( \left( \frac{t_1 -f(x)_1}{S(y)}, \frac{t_2 - f(x)_2}{S(y)}, \cdots, \frac{t_d - f(x)_d}{S(y)} \right) \right) \cdot \frac{1}{(S(x))^d} \mathrm{d}t_1 \mathrm{d}t_2 \cdots \mathrm{d}t_d \nonumber
\end{eqnarray}
\begin{eqnarray}
\biggl[ \hspace{-0.3cm} &\because& \hspace{-0.3cm} \frac{\sum_{i=1}^d |t_i - f(x)_i|}{S(y)} < \frac{\sum_{i=1}^d |t_i - f(x)_i|}{S(x)} \biggr] \nonumber\\
\hspace{-0.2cm} &\leq& \hspace{-0.2cm} \left( \max_{z,z': \, ||z||_1 + 1 = ||z'||_1} \frac{h(z)}{h(z')} \right) \nonumber\\
\hspace{-0.4cm} && \cdot h\left( \left( \frac{|t_1 - f(x)_1| + S(y)}{S(y)}, \frac{t_2 - f(x)_2}{S(y)}, \cdots, \frac{t_d - f(x)_d}{S(y)} \right) \right) \cdot \frac{1}{(S(x))^d} \mathrm{d}t_1 \mathrm{d}t_2 \cdots \mathrm{d}t_d \nonumber\\
\hspace{-0.2cm} &\leq& \hspace{-0.2cm} \left( \max_{z,z': \, ||z||_1 + 1 = ||z'||_1} \frac{h(z)}{h(z')} \right) \nonumber\\
\hspace{-0.4cm} && \cdot h\left( \left( \frac{t_1 - f(y)_1}{S(y)}, \frac{t_2 - f(y)_2}{S(y)}, \cdots, \frac{t_d - f(y)_d}{S(y)} \right) \right) \cdot \frac{1}{(S(x))^d} \mathrm{d}t_1 \mathrm{d}t_2 \cdots \mathrm{d}t_d \nonumber\\
\hspace{-0.2cm} &\leq& \hspace{-0.2cm} \left( \max_{z,z': \, ||z||_1 + 1 = ||z'||_1} \frac{h(z)}{h(z')} \right) \cdot e^{\beta \cdot d} \nonumber\\
\hspace{-0.4cm} && \cdot h\left( \left( \frac{t_1 - f(y)_1}{S(y)}, \frac{t_2 - f(y)_2}{S(y)}, \cdots, \frac{t_d - f(y)_d}{S(y)} \right) \right) \cdot \frac{1}{(S(y))^d} \mathrm{d}t_1 \mathrm{d}t_2 \cdots \mathrm{d}t_d \nonumber\\
\biggl[ \hspace{-0.3cm} &\because& \hspace{-0.3cm} \frac{S(y)}{S(x)} \leq e^{\beta} \biggr] \nonumber\\
\hspace{-0.2cm} &=& \hspace{-0.2cm} \left( \max_{z,z': \, ||z||_1 + 1 = ||z'||_1} \frac{h(z)}{h(z')} \right) \cdot e^{\beta \cdot d} \cdot \Pr[M(y) = t]. \nonumber
\end{eqnarray}
\end{proof}

We then describe the method for constructing $(\epsilon,\beta)$-smooth indistinguishable distributions for this multi-dimensional case. With reference to the one-dimensional case and condition (9), $h(z)$ can be represented in the form of $a \cdot g\left( ||z||_1 \right)$ using {\it any} suitable function $g$. Specifically, the following equality holds:
\begin{eqnarray}
&& h(z) = a \cdot \frac{1}{e^{\epsilon' \cdot k}} \cdot g\left( \frac{||z||_1-b_k}{e^{\beta \cdot k}} \right) \ \ (b_k \leq ||z||_1 < b_{k+1}). \nonumber
\end{eqnarray}
Here, $\Pr[b_k \leq ||z||_1 < b_{k+1}]$ can be computed as
\begin{eqnarray}
\hspace{-0.4cm} && \hspace{-0.2cm} 2^d \cdot \Pr\left[ (\forall i: \, z_i \geq 0) \ \land \ b_k \leq \sum_{i=1}^d z_i < b_{k+1} \right] \nonumber\\
\hspace{-0.4cm} &=& \hspace{-0.2cm} 2^d \cdot \int_0^{b_{k+1}} \int_0^{b_{k+1}-z_1} \cdots \int_{\max(0,b_k-z_1-\cdots-z_{d-1})}^{b_{k+1}-z_1-\cdots-z_{d-1}} h(z) \mathrm{d}z_d \cdots \mathrm{d}z_2 \mathrm{d}z_1 \nonumber\\
\hspace{-0.4cm} &=& \hspace{-0.2cm} a \cdot 2^d \cdot \frac{1}{e^{\epsilon' \cdot k}} \cdot \int_0^{b_{k+1}} \cdots \int_{\max(0,b_k-z_1-\cdots-z_{d-1})}^{b_{k+1}-z_1-\cdots-z_{d-1}} g\left( \frac{||z||_1 - b_k}{e^{\beta \cdot k}} \right) \mathrm{d}z_d \cdots \mathrm{d}z_1. \nonumber
\end{eqnarray}
Because $\sum_{k=0}^{\infty} \Pr[b_k \leq ||z||_1 < b_{k+1}] = 1$, $a$ should be set to $\frac{1}{2^d \cdot \sum_{k=0}^{\infty} \left( \frac{1}{e^{\epsilon' \cdot k}} \cdot X_k \right)}$, where $X_k$ is
\begin{eqnarray}
\int_0^{b_{k+1}} \cdots \int_{\max(0,b_k-z_1-\cdots-z_{d-1})}^{b_{k+1}-z_1-\cdots-z_{d-1}} g\left( \frac{||z||_1 - b_k}{e^{\beta \cdot k}} \right) \mathrm{d}z_d \cdots \mathrm{d}z_1. \nonumber
\end{eqnarray}\\

Note that $X_k \leq (b_{k+1})^d$ and 
\begin{eqnarray}
\sum_{k=0}^{\infty} \left( \frac{1}{e^{\epsilon' \cdot k}} \cdot X_k \right) \leq \begin{cases}
    \frac{e^{2\beta \cdot d}}{(e^{\beta}-1)^d} \cdot \sum_{k=0}^{\infty} \frac{1}{e^{(\epsilon' - \beta \cdot d) \cdot k}} \ \ \ \ \ (\beta > 0)\\
    \sum_{k=0}^{\infty} \frac{(k+1)^d}{e^{\epsilon' \cdot k}} \ \ \ \ \ \ \ \ \ \ \ \ \ \ \ \ \ \ \ \ \, (\beta = 0)
\end{cases}; \nonumber
\end{eqnarray}
therefore, when $\epsilon' > \beta \cdot d$ (appeared in (9)), $a$ and $h$ are determined. In fact, we can employ the same function for $g$ as in the one-dimensional case, and $\epsilon'$ can be determined using $\epsilon$ and $\beta$ based on Lemma 12 and Theorem 15. For example, when $g$ is based on an exponential function and $\beta = 0$, the value of $h(z)$ is $\left( \frac{\epsilon}{2} \right)^d \cdot \exp(-\epsilon \cdot ||z||_1)$; consequently, the mechanism (11) becomes identical to the Laplace mechanism. 

Regarding the noise amount of mechanism (11), the value of $\mathbb{E}[||Z||_1]$ is
\begin{eqnarray}
2^d \cdot \sum_{k=0}^{\infty} \left( \int_0^{b_{k+1}} \cdots \int_{\max(0,b_k-z_1-\cdots-z_{d-1})}^{b_{k+1}-z_1-\cdots-z_{d-1}} ||z||_1 \cdot h(z) \mathrm{d}z_d \cdots \mathrm{d}z_1 \right) = \frac{\sum_{k=0}^{\infty} \left( \frac{1}{e^{\epsilon' \cdot k}} \cdot Y_k \right)}{\sum_{k=0}^{\infty} \left( \frac{1}{e^{\epsilon' \cdot k}} \cdot X_k \right)}, \nonumber
\end{eqnarray}
where $Y_k$ is
\begin{eqnarray}
\int_0^{b_{k+1}} \cdots \int_{\max(0,b_k-z_1-\cdots-z_{d-1})}^{b_{k+1}-z_1-\cdots-z_{d-1}} ||z||_1 \cdot g\left( \frac{||z||_1 - b_k}{e^{\beta \cdot k}} \right) \mathrm{d}z_d \cdots \mathrm{d}z_1. \nonumber
\end{eqnarray}
Based on $Y_k \leq (b_{k+1})^{d+1}$, $\mathbb{E}[||Z||_1]$ converges when $\epsilon' > \beta \cdot (d+1)$. 
With this in mind, we compare mechanism (11) with existing basic mechanisms in Section 4.3.
\subsection{Comparison with Existing Mechanisms}

Herein, for reference, we compare the expected noise amount of mechanisms using $(\epsilon,\beta)$-smooth indistinguishable distributions with that of existing mechanisms. Furthermore, we present experimental evaluation of $Z$, which verify the consistency with the theoretical results. The Python codes for the experiments are provided on the GitHub page. 

\begin{figure}[htbt]
  \centering
  (SID-I) \ \ \ \ \ \ \ \ \ \ \ \ \ \ \ \ \ \ \ \ \ \ \ \ \ \ \ \ \ \ \ \ \ (SID-II) \ \ \ \ \ \ \ \ \ \ \ \ \ \ \ \ \ \ \ \ \ \ \ \ \ \ \ \ \ \ \ \ \ (SID-III) \ \ \ \ \ \ \ \ \ \ \ \ \ \ \ \ \ \ \ \ \ \ \ \ \ \ \ \ \ \ \ \ \ \\
  \includegraphics[width=4.5cm]{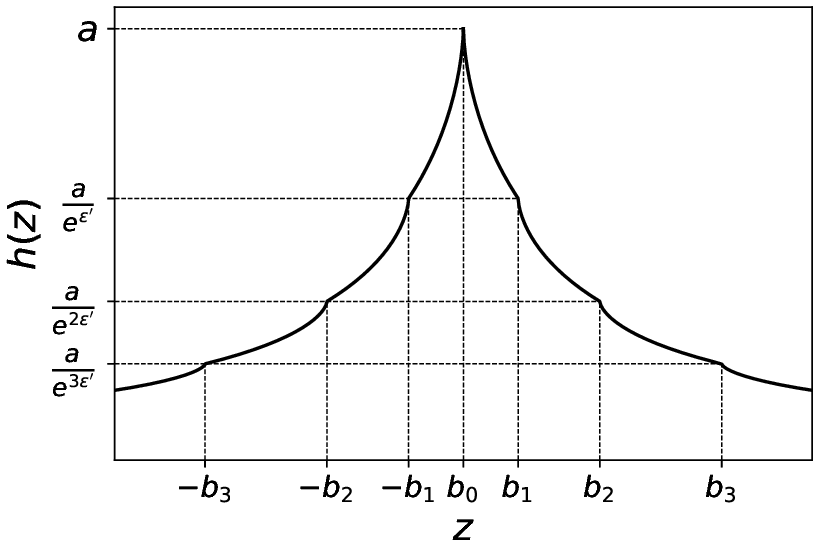} \ \ \includegraphics[width=4.5cm]{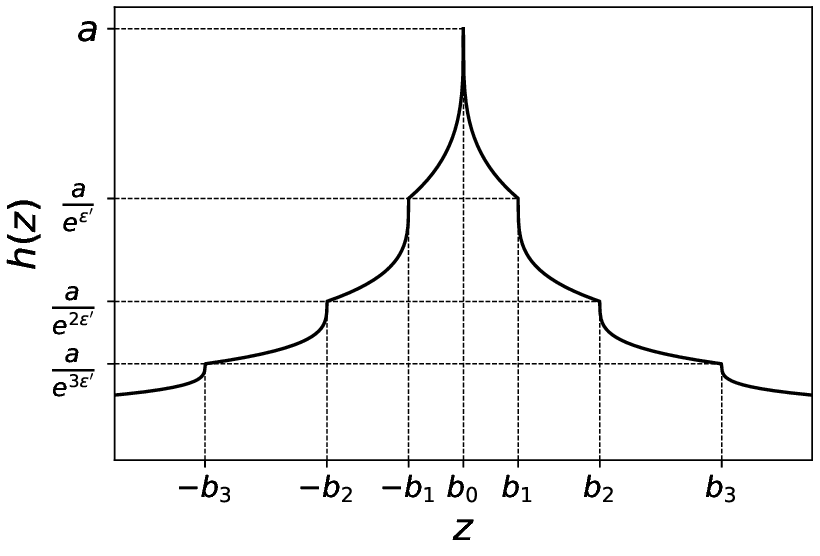} \ \ \includegraphics[width=4.5cm]{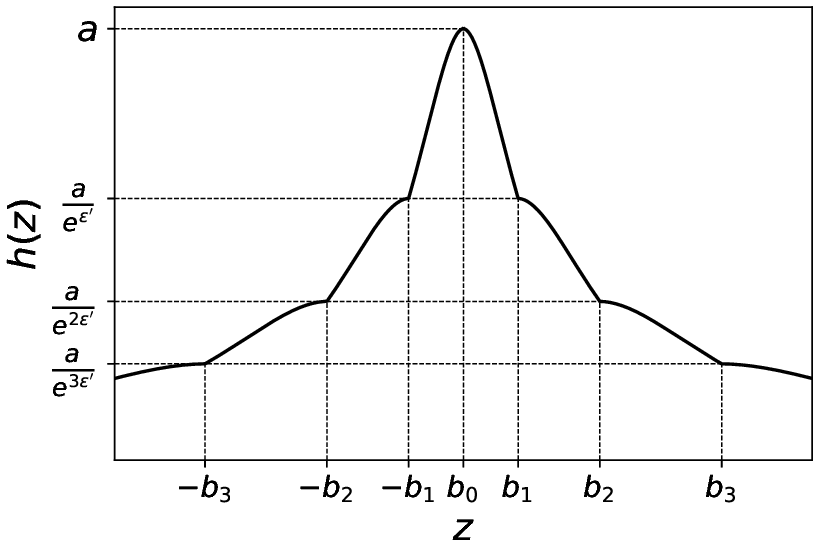} \ \ \\
  \ (SID-IV) \ \ \ \ \ \ \ \ \ \ \ \ \ \ \ \ \ \ \ \ \ \ \ \ \ \ \ \ \ \ \ \ \ (SID-V) \ \ \ \ \ \ \ \ \ \ \ \ \ \ \ \ \ \ \ \ \ \ \ \ \ \ \ \ \ \ \ \ \ (SID-VI) \ \ \ \ \ \ \ \ \ \ \ \ \ \ \ \ \ \ \ \ \ \ \ \ \ \ \ \ \ \ \ \ \ \\
  \ \ \includegraphics[width=4.5cm]{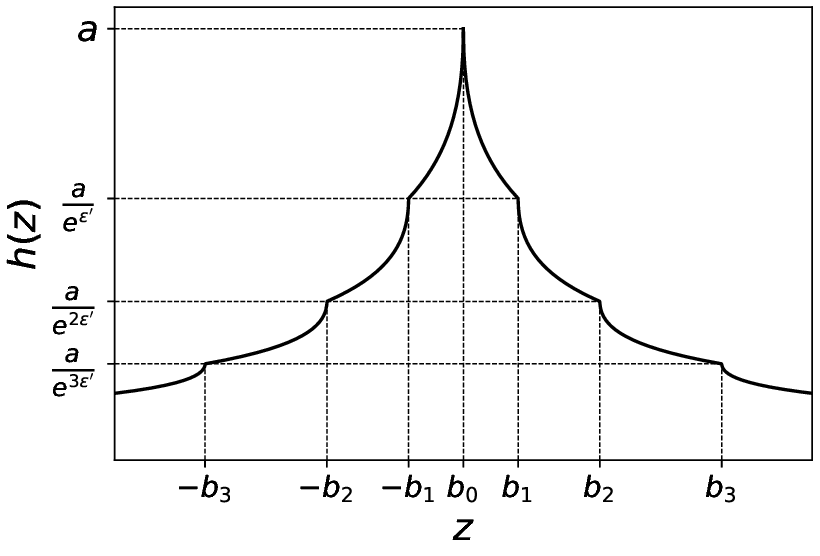} \ \ \includegraphics[width=4.5cm]{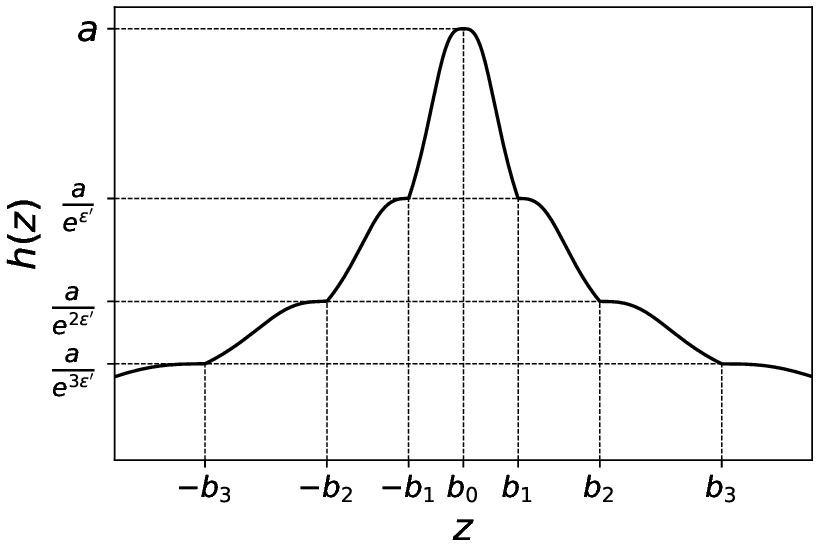} \ \ \includegraphics[width=4.5cm]{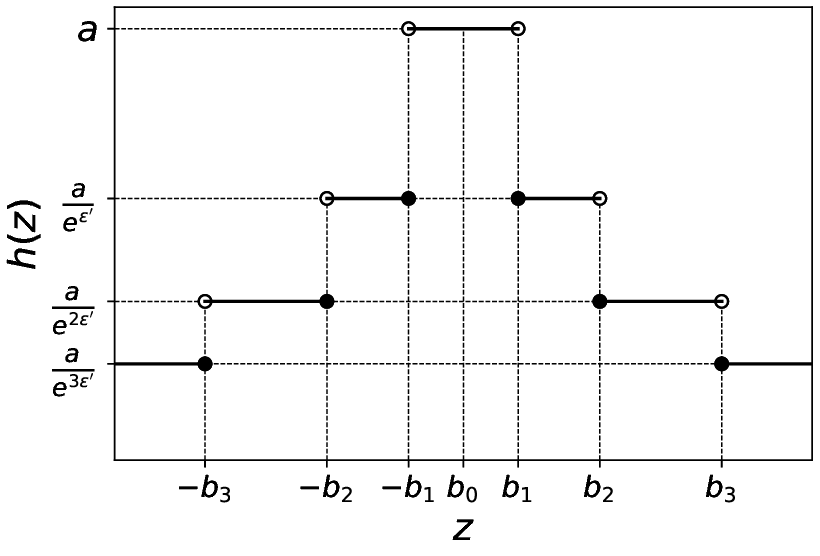} \ \ 
  \vspace{-0.6cm}
  \caption{Image diagrams of one-dimensional $(\epsilon,\beta)$-smooth indistinguishable distributions for the experiments. Note that the values of $a$ and $\epsilon'$ are case-specific.}
  \label{fig3}
\end{figure}
\vspace{0.2cm}
Regarding $g$, we selected as representative functions those obtained by setting the value of $g(z)$ $(0 \leq z < e^{\beta})$ to the following six: (SID-I) $\exp\left( - \frac{\epsilon'}{e^{\beta \cdot r}} \cdot z^r \right)$, (SID-II) $-\frac{e^{\epsilon'} - 1}{e^{\epsilon' + \beta \cdot r}} \cdot z^r + 1$, (SID-III) $\frac{e^{\beta \cdot r}}{(e^{\epsilon'} - 1) \cdot z^r + e^{\beta \cdot r}}$, (SID-IV) \ \ $-\frac{e^{\epsilon'} - 1}{e^{\epsilon'} \cdot \ln(e^{\beta \cdot r} + 1)} \cdot \ln(z^r+1) + 1$, (SID-V) $\frac{\ln(e^{\beta \cdot r} + 1)}{(e^{\epsilon'} - 1) \cdot \ln(z^r + 1) + \ln(e^{\beta \cdot r} + 1)}$, and (SID-VI) $1$. For the first five cases, we selected $r \, (>0)$ to minimize the expected noise amount (under $\epsilon' > \beta \cdot (d+1)$). The value of $\epsilon'$ was determined from Theorem 11. Figure \ref{fig3} presents image diagrams of the constructed $(\epsilon, \beta)$-smooth indistinguishable distribution.

As existing mechanisms for comparison, we considered basic global sensitivity- and smooth sensitivity-based mechanisms, specifically the Laplace mechanism and those based on the distributions with the following $h$: $h(z) =$ (SS-I) $\frac{\sqrt{2}}{\pi (z^4+1)}$, (SS-II) $\frac{2}{\pi (z^2+1)^2}$, and (SS-III) $\frac{3}{2\pi(z^6+1)}$, with reference to existing studies \cite{17,28,29}. For cases (SS-I), (SS-II), and (SS-III), the values of $(\alpha, \beta)$ are $\left( \frac{\epsilon}{2 \cdot 3^{\frac{3}{4}}}, \frac{\epsilon}{6} \right)$, $\left( \frac{\epsilon}{4}, \frac{\epsilon}{6} \right)$, and $\left( \frac{\epsilon}{2 \cdot 5^{\frac{5}{6}}}, \frac{\epsilon}{10} \right)$, respectively. 
\vspace{0.2cm}
\subsubsection{One-dimensional Case}

We first discuss the one-dimensional case. To ensure a fair comparison, the values of $\mathbb{E}\left[ \frac{|M(x) - f(x)|}{S(x)} \right]$ were computed in this experiment for each mechanism based on (1), (2), and (6), where $S(x)$ is the $\beta$-smooth sensitivity. The results when $\epsilon = 5$ are shown in Table \ref{table1}.

\begin{table*}[htbt]
    \centering
    \caption{Values of $\mathbb{E}\left[ \frac{|M(x) - f(x)|}{S(x)} \right]$ when $\epsilon = 5$.}
    \vspace{-0.3cm}
    \begin{tabular}{c||c|c|c|c|c|c|c}
        \multirow{2}{*}{$\epsilon = 5$} & \multicolumn{7}{c}{$\beta$} \\ \cline{2-8}
        & 0 & 0.4 & 0.8 & 1.2 & 1.6 & 2.0 & 2.4 \\ \hline
       LM & 0.2 & \ding{56} & \ding{56} & \ding{56} & \ding{56} & \ding{56} & \ding{56} \\
       SS-I & 0.322 & 0.424 & 0.620 & 1.15 & 8.06 & \ding{56} & \ding{56}  \\
       SS-II & 0.255 & 0.335 & 0.490 & 0.909 & 6.37 & \ding{56} & \ding{56} \\
       SS-III & 0.442 & 0.736 & 2.21 & \ding{56} & \ding{56} & \ding{56} & \ding{56} \\ \hdashline
       SID-I & 0.187 & 0.285 & 0.442 & 0.711 & 1.23 & 2.58 & 14.6 \\
       SID-II & 0.285 & 0.432 & 0.665 & 1.06 & 1.79 & 3.67 & 20.2 \\
       SID-III & 0.144 & 0.222 & 0.347 & 0.563 & 0.987 & 2.11 & \textbf{12.3} \\
       SID-IV & 0.282 & 0.427 & 0.657 & 1.04 & 1.77 & 3.62 & 19.9 \\
       SID-V & \textbf{0.137} & \textbf{0.203} & \textbf{0.303} & \textbf{0.465} & \textbf{0.774} & \textbf{1.90} & \ding{56} \\
       SID-VI & 0.507 & 0.774 & 1.24 & 2.37 & 15.9 & \ding{56} & \ding{56}
       \end{tabular}
    \label{table1}
\end{table*}

In the existing smooth sensitivity-based mechanisms, the range of possible values for $\beta'$ in Lemma 8 is $\left[0, \frac{\epsilon}{3} \right)$ for (SS-I) and (SS-II), and $\left[ 0, \frac{\epsilon}{5} \right)$ for (SS-III); therefore, mechanisms cannot be constructed for the other cases. In contrast, when using the proposed approach, the range of $\beta$ values for computing $S(x)$ could be broader; the narrowest range was observed in (SID-VI) because $\epsilon'$ was set to $\epsilon - \beta$ (the worst case). Additionally, for all $\beta$ values in the table, the expected noise amount in (SID-I), (SID-III), and (SID-V) was significantly lower than those of existing mechanisms including the Laplace mechanism (LM). Among these, (SID-V) achieved the smallest values in nearly all cases. However, when $\beta = 2.4$, the value of $\epsilon'$ decreased in (SID-V); therefore, (SID-III) outperformed (SID-V). Similar results were observed across other $\epsilon$ cases, which are provided on the GitHub page. Based on these results and Figure \ref{fig3}, future work will focus on determining the ``optimal'' $g$ when $\epsilon$ and $\beta$ are given.
\vspace{0.1cm}
\subsubsection{Multi-dimensional Case}

Further, we discuss the multi-dimensional case. Herein, we considered the $d = 2$ case and compared the values of $\mathbb{E}\left[ \frac{||M(x) - f(x)||_1}{S(x)} \right]$ based on (1), (2), and (11). For existing mechanisms, we used the two-dimensional product of independent copies of $h$ in each case. The results when $\epsilon = 5$ are shown in Table \ref{table2}.

\begin{table*}[htbt]
    \centering
    \caption{Values of $\mathbb{E}\left[ \frac{||M(x) - f(x)||_1}{S(x)} \right]$ when $d = 2$ and $\epsilon = 5$.}
    \vspace{-0.3cm}
    \begin{tabular}{c||c|c|c|c|c|c|c}
        \multirow{2}{*}{$\epsilon = 5$} & \multicolumn{7}{c}{$\beta$} \\ \cline{2-8}
        & 0 & 0.2 & 0.4 & 0.6 & 0.8 & 1.0 & 1.2 \\ \hline
       LM & 0.4 & \ding{56} & \ding{56} & \ding{56} & \ding{56} & \ding{56} & \ding{56} \\
       SS-I & 0.645 & 0.848 & 1.24 & 2.30 & 16.1 & \ding{56} & \ding{56} \\
       SS-II & 0.509 & 0.670 & 0.979 & 1.82 & 12.7 & \ding{56} & \ding{56} \\
       SS-III & 0.883 & 1.47 & 4.42 & \ding{56} & \ding{56} & \ding{56} & \ding{56} \\ \hdashline
       SID-I & 0.399 & 0.502 & 0.639 & 0.830 & 1.11 & 1.56 & 2.40 \\
       SID-II & 0.499 & 0.622 & 0.784 & 1.00 & 1.32 & 1.82 & 2.74 \\
       SID-III & \textbf{0.349} & \textbf{0.446} & \textbf{0.568} & \textbf{0.745} & \textbf{1.01} & \textbf{1.44} & \textbf{2.24} \\
       SID-IV & 0.496 & 0.618 & 0.779 & 0.998 & 1.31 & 1.81 & 2.87 \\
       SID-V & 0.360 & 0.472 & 0.611 & 0.844 & 1.31 & 2.51 & 10.1 \\
       SID-VI & 0.685 & 0.864 & 1.14 & 1.66 & 3.26 & \ding{56} & \ding{56} 
    \end{tabular}
    \label{table2}
    \vspace{-0.2cm}
\end{table*}

Table \ref{table2} indicates that, also when $d = 2$, the proposed approach significantly reduces the expected noise amount compared to existing mechanisms while expanding the range of possible $\beta$ values. In particular, even (SID-VI) could outperform existing mechanisms for certain $\beta$. This is because the distribution is constructed based on the two-dimensional $L_1$ norm, rather than a simple product of one-dimensional distributions. In Table \ref{table2}, (SID-III) achieved the best results, primarily because the value of $\frac{X_{k+1}}{X_k}$ differs from that in the one-dimensional case. The additional results for other $\epsilon$ cases and when $d = 3$ are provided on the GitHub page. An important challenge for the future is to investigate larger $d$ cases, including the development of methods for efficiently constructing $(\epsilon,\beta)$-smooth indistinguishable distributions.

Regarding the $\beta$ value in practice, it should be determined based on factors such as $\mathbb{E}[S(x) \cdot ||Z||_1]$ and depends on the query function $f$; therefore, it must be considered in light of each specific analytical task. However, the results suggest that the smooth indistinguishable distributions can significantly reduce the expected noise amount compared to existing mechanisms using the Laplace distribution and $(\alpha,\beta)$-admissible distributions, especially when $\beta$ is large.
\subsubsection{Computation of $Z$}

We also experimentally evaluated the values of $\frac{||M(x)-f(x)||_1}{S(x)}$.

\begin{algorithm}
    \caption{Algorithm for Computing $Z$ in Mechanism (6)}
    \begin{algorithmic}[1]
        \renewcommand{\algorithmicrequire}{\textbf{Input:}}
        \renewcommand{\algorithmicensure}{\textbf{Output:}}
        \REQUIRE One-dimensional $(\epsilon,\beta)$-smooth indistinguishable distribution $h$.
        \ENSURE $Z$ derived from $h$.\\
        \STATE Denote $S_k$ as $\int_0^{b_k} h(z) \mathrm{d}z = \frac{1}{2} \cdot \left( 1 - \frac{1}{e^{(\epsilon' - \beta) \cdot k}} \right)$.
        \STATE $c$ is selected uniformly randomly from $\left( -\frac{1}{2}, \frac{1}{2} \right)$.
        \STATE Obtain $k$ satisfying $S_k \leq |c| < S_{k+1}$.
        \STATE Obtain $x$ satisfying $|c| - S_k = \int_{b_k}^{b_k+x} h(z) \mathrm{d}z \left(= \frac{1}{e^{(\epsilon'-\beta) \cdot k}} \cdot \int_0^{\frac{x}{e^{\beta \cdot k}}} h(z) \mathrm{d}z \right)$.
        \STATE $Z = (b_k + x) \cdot \frac{c}{|c|}$.
    \end{algorithmic}
\end{algorithm}

\begin{algorithm}
    \caption{Algorithm for Computing $Z$ in Mechanism (11)}
    \begin{algorithmic}[1]
        \renewcommand{\algorithmicrequire}{\textbf{Input:}}
        \renewcommand{\algorithmicensure}{\textbf{Output:}}
        \REQUIRE $d$-dimensional $(\epsilon,\beta)$-smooth indistinguishable distribution $h$.
        \ENSURE $Z$ derived from $h$.\\
        \STATE Denote $S_k$ as $\sum_{i=1}^k \left( \int_0^{b_i} \cdots \int_{\max(0,b_{i-1}-z_1-\cdots-z_{d-1})}^{b_i-z_1-\cdots-z_{d-1}} h(z) \mathrm{d}z_d \cdots \mathrm{d}z_1 \right)$.
        \STATE $c$ is selected uniformly randomly from $\left[ 0, \, \frac{1}{2^d} \right)$.
        \STATE Obtain $k$ satisfying $S_k \leq c < S_{k+1}$.
        \STATE Obtain $x$ satisfying
        \begin{eqnarray}
        c - S_k = \int_0^{b_k+x} \cdots \int_{\max(0,b_k-z_1-\cdots-z_{d-1})}^{b_k+x-z_1-\cdots-z_{d-1}} h(z) \mathrm{d}z_d \cdots \mathrm{d}z_1. \nonumber
        \end{eqnarray}
        \STATE $Z$ is selected uniformly randomly from $\{z \, | \, ||z||_1 = b_k + x\}$.
    \end{algorithmic}
\end{algorithm}

Algorithms 1 and 2 show methods for computing $Z$ in mechanisms (6) and (11). The procedure utilizes the inverse transform sampling. We performed $100$ iterations of computing the average of $100$ runs using the algorithms, and then obtained the overall average, as well as the maximum and minimum values. Tables \ref{tableC1} and \ref{tableC2} show the results.
\vspace{0.1cm}
{\small
\begin{table*}[htbt]
    \centering
    \caption{Values of $\frac{|M(x) - f(x)|}{S(x)}$ when $\epsilon = 5$.}
    \vspace{-0.3cm}
    \begin{tabular}{c||c|c|c|c|c|c|c|c|c|c}
        \multirow{2}{*}{$\epsilon = 5$} & \multicolumn{10}{c}{$\beta$} \\ \cline{2-11}
        & \multicolumn{2}{c|}{0} & \multicolumn{2}{c|}{0.4} & \multicolumn{2}{c|}{0.8} & \multicolumn{2}{c|}{1.2} & \multicolumn{2}{c}{1.6} \\ \hline
        \multirow{2}{*}{LM} & \multirow{2}{*}{Ave. 0.201} & \multicolumn{1}{c|}{Max 0.253} & \multicolumn{2}{c|}{\multirow{2}{*}{\ding{56}}} & \multicolumn{2}{c|}{\multirow{2}{*}{\ding{56}}} & \multicolumn{2}{c|}{\multirow{2}{*}{\ding{56}}} & \multicolumn{2}{c}{\multirow{2}{*}{\ding{56}}} \\
        & & \multicolumn{1}{c|}{min 0.148} & \multicolumn{2}{c|}{} & \multicolumn{2}{c|}{} & \multicolumn{2}{c|}{} & \multicolumn{2}{c}{} \\ \hline
        \multirow{2}{*}{SS-I} & \multirow{2}{*}{Ave. 0.323} & Max 0.441 & \multirow{2}{*}{0.422} & 0.556 & \multirow{2}{*}{0.615} & 0.830 & \multirow{2}{*}{1.15} & 1.44 & \multirow{2}{*}{8.16} & 10.9 \\
        & & min 0.255 &  & 0.354 &  & 0.511 &  & 0.958 &  & 5.92 \\ \hline
        \multirow{2}{*}{SS-II} & \multirow{2}{*}{Ave. 0.254} & Max 0.323 & \multirow{2}{*}{0.335} & 0.453 & \multirow{2}{*}{0.488} & 0.684 & \multirow{2}{*}{0.911} & 1.17 & \multirow{2}{*}{6.51} & 9.07 \\
        & & min 0.201 &  & 0.265 &  & 0.368 &  & 0.658 &  & 4.67 \\ \hline
        \multirow{2}{*}{SS-III} & \multirow{2}{*}{Ave. 0.444} & \multicolumn{1}{c|}{Max 0.503} & \multirow{2}{*}{0.729} & \multicolumn{1}{c|}{0.848} & \multirow{2}{*}{2.20} & \multicolumn{1}{c|}{2.68} & \multicolumn{2}{c|}{\multirow{2}{*}{\ding{56}}}    & \multicolumn{2}{c}{\multirow{2}{*}{\ding{56}}} \\
        & & \multicolumn{1}{c|}{min 0.370} & & \multicolumn{1}{c|}{0.606} & & \multicolumn{1}{c|}{1.88} & \multicolumn{2}{c|}{} & \multicolumn{2}{c}{} \\ \hline
        \multirow{2}{*}{SID-I} & \multirow{2}{*}{Ave. 0.186} & Max 0.240 & \multirow{2}{*}{0.285} & 0.360 & \multirow{2}{*}{0.444} & 0.571 & \multirow{2}{*}{0.714} & 1.01 & \multirow{2}{*}{1.20} & 1.81 \\
        & & min 0.137 &  & 0.194 &  & 0.324 &  & 0.482 &  & 0.759 \\ \hline
        \multirow{2}{*}{SID-II} & \multirow{2}{*}{Ave. 0.284} & Max 0.347 & \multirow{2}{*}{0.430} & 0.513 & \multirow{2}{*}{0.675} & 0.817 & \multirow{2}{*}{1.05} & 1.45 & \multirow{2}{*}{1.76} & 2.42 \\
        & & min 0.239 &  & 0.328 &  & 0.500 &  & 0.801 &  & 1.24 \\ \hline
        \multirow{2}{*}{SID-III} & \multirow{2}{*}{Ave. 0.146} & Max 0.195 & \multirow{2}{*}{0.224} & 0.318 & \multirow{2}{*}{0.352} & 0.475 & \multirow{2}{*}{0.583} & 0.926 & \multirow{2}{*}{0.989} & 1.60 \\
        & & min 0.102 &  & 0.146 &  & 0.248 &  & 0.368 &  & 0.570 \\ \hline
        \multirow{2}{*}{SID-IV} & \multirow{2}{*}{Ave. 0.278} & Max 0.341 & \multirow{2}{*}{0.433} & 0.522 & \multirow{2}{*}{0.659} & 0.808 & \multirow{2}{*}{1.05} & 1.37 & \multirow{2}{*}{1.71} & 2.30 \\
        & & min 0.215 &  & 0.315 &  & 0.470 &  & 0.826 &  & 1.10 \\ \hline
        \multirow{2}{*}{SID-V} & \multirow{2}{*}{Ave. 0.137} & Max 0.183 & \multirow{2}{*}{0.205} & 0.288 & \multirow{2}{*}{0.310} & 0.455 & \multirow{2}{*}{0.469} & 0.707 & \multirow{2}{*}{0.752} & 1.62 \\
        & & min 0.0946 &  & 0.138 &  & 0.219 &  & 0.289 &  & 0.455 \\ \hline
        \multirow{2}{*}{SID-VI} & \multirow{2}{*}{Ave. 0.507} & Max 0.591 & \multirow{2}{*}{0.774} & 0.909 & \multirow{2}{*}{1.24} & 1.70 & \multirow{2}{*}{2.27} & 3.44 & \multirow{2}{*}{11.0} & 96.2 \\
        & & min 0.444 &  & 0.649 &  & 1.03 &  & 1.71 &  & 3.71
    \end{tabular}
    \label{tableC1}
\end{table*}}

{\small
\begin{table*}[htbt]
    \centering
    \caption{Values of $\frac{||M(x) - f(x)||_1}{S(x)}$ when $d = 2$ and $\epsilon = 5$.}
    \vspace{-0.3cm}
    \begin{tabular}{c||c|c|c|c|c|c|c|c|c|c}
        \multirow{2}{*}{$\epsilon = 5$} & \multicolumn{10}{c}{$\beta$} \\ \cline{2-11}
        & \multicolumn{2}{c|}{0} & \multicolumn{2}{c|}{0.2} & \multicolumn{2}{c|}{0.4} & \multicolumn{2}{c|}{0.6} & \multicolumn{2}{c}{0.8} \\ \hline
        \multirow{2}{*}{LM} & \multirow{2}{*}{Ave. 0.397} & \multicolumn{1}{c|}{Max 0.471} & \multicolumn{2}{c|}{\multirow{2}{*}{\ding{56}}} & \multicolumn{2}{c|}{\multirow{2}{*}{\ding{56}}} & \multicolumn{2}{c|}{\multirow{2}{*}{\ding{56}}} & \multicolumn{2}{c}{\multirow{2}{*}{\ding{56}}} \\
        & & \multicolumn{1}{c|}{min 0.300} & \multicolumn{2}{c|}{} & \multicolumn{2}{c|}{} & \multicolumn{2}{c|}{} & \multicolumn{2}{c}{} \\ \hline
        \multirow{2}{*}{SS-I} & \multirow{2}{*}{Ave. 0.646} & Max 0.867 & \multirow{2}{*}{0.836} & 1.00 & \multirow{2}{*}{1.25} & 1.60 & \multirow{2}{*}{2.33} & 3.09 & \multirow{2}{*}{16.2} & 20.5 \\
        & & min 0.532 &  & 0.659 &  & 0.946 &  & 1.88 &  & 12.7 \\ \hline
        \multirow{2}{*}{SS-II} & \multirow{2}{*}{Ave. 0.510} & Max 0.728 & \multirow{2}{*}{0.670} & 0.956 & \multirow{2}{*}{0.992} & 1.46 & \multirow{2}{*}{1.81} & 2.41 & \multirow{2}{*}{12.7} & 17.9 \\
        & & min 0.399 &  & 0.499 &  & 0.760 &  & 1.29 &  & 10.1 \\ \hline
        \multirow{2}{*}{SS-III} & \multirow{2}{*}{Ave. 0.889} & \multicolumn{1}{c|}{Max 1.03} & \multirow{2}{*}{1.48} & \multicolumn{1}{c|}{1.75} & \multirow{2}{*}{4.43} & \multicolumn{1}{c|}{5.22} & \multicolumn{2}{c|}{\multirow{2}{*}{\ding{56}}}    & \multicolumn{2}{c}{\multirow{2}{*}{\ding{56}}} \\
        & & \multicolumn{1}{c|}{min 0.737} & & \multicolumn{1}{c|}{1.25} & & \multicolumn{1}{c|}{3.43} & \multicolumn{2}{c|}{} & \multicolumn{2}{c}{} \\ \hline
        \multirow{2}{*}{SID-I} & \multirow{2}{*}{Ave. 0.398} & Max 0.477 & \multirow{2}{*}{0.500} & 0.590 & \multirow{2}{*}{0.638} & 0.766 & \multirow{2}{*}{0.826} & 0.961 & \multirow{2}{*}{1.13} & 1.44 \\
        & & min 0.325 &  & 0.398 &  & 0.540 &  & 0.673 &  & 0.873 \\ \hline
        \multirow{2}{*}{SID-II} & \multirow{2}{*}{Ave. 0.497} & Max 0.572 & \multirow{2}{*}{0.621} & 0.692 & \multirow{2}{*}{0.778} & 0.889 & \multirow{2}{*}{1.01} & 1.18 & \multirow{2}{*}{1.31} & 1.63 \\
        & & min 0.436 &  & 0.523 &  & 0.675 &  & 0.823 &  & 1.01 \\ \hline
        \multirow{2}{*}{SID-III} & \multirow{2}{*}{Ave. 0.346} & Max 0.434 & \multirow{2}{*}{0.443} & 0.555 & \multirow{2}{*}{0.570} & 0.753 & \multirow{2}{*}{0.745} & 1.00 & \multirow{2}{*}{0.992} & 1.36 \\
        & & min 0.293 &  & 0.343 &  & 0.473 &  & 0.589 &  & 0.775 \\ \hline
        \multirow{2}{*}{SID-IV} & \multirow{2}{*}{Ave. 0.498} & Max 0.607 & \multirow{2}{*}{0.619} & 0.698 & \multirow{2}{*}{0.774} & 0.919 & \multirow{2}{*}{0.984} & 1.17 & \multirow{2}{*}{1.31} & 1.80 \\
        & & min 0.431 &  & 0.527 &  & 0.668 &  & 0.832 &  & 1.03 \\ \hline
        \multirow{2}{*}{SID-V} & \multirow{2}{*}{Ave. 0.336} & Max 0.423 & \multirow{2}{*}{0.447} & 0.536 & \multirow{2}{*}{0.577} & 0.700 & \multirow{2}{*}{0.818} & 1.07 & \multirow{2}{*}{1.28} & 1.66 \\
        & & min 0.259 &  & 0.357 &  & 0.451 &  & 0.630 &  & 0.926 \\ \hline
        \multirow{2}{*}{SID-VI} & \multirow{2}{*}{Ave. 0.688} & Max 0.762 & \multirow{2}{*}{0.868} & 0.959 & \multirow{2}{*}{1.13} & 1.32 & \multirow{2}{*}{1.65} & 2.05 & \multirow{2}{*}{3.20} & 4.47 \\
        & & min 0.631 &  & 0.792 &  & 0.987 &  & 1.39 &  & 2.35
    \end{tabular}
    \label{tableC2}
    \vspace{-0.1cm}
\end{table*}}

The results in Tables \ref{tableC1} and \ref{tableC2} are mostly consistent with the theoretical values in Tables \ref{table1} and \ref{table2}, confirming that the proposed $(\epsilon,\beta)$-smooth indistinguishable distributions indeed significantly outperform existing ones.

\subsection{Summary}

In this section, we proposed $(\epsilon,\beta)$-smooth indistinguishable distributions for more general constructions of $\epsilon$-differentially private mechanisms. Promising future directions are the following:
\begin{enumerate}
    \item[a)] Developing advanced mechanisms, such as bounded and unbiased mechanisms, using smooth indistinguishable distributions;
    \item[b)] Applying the proposed framework to private selection tasks;
    \item[c)] Pursuing further theoretical refinements, including the development of efficient computational methods for the multi-dimensional case.
\end{enumerate}

Here, we provide an initial outline of the advancement of the staircase mechanism, which is the main content of Section 5. Notably, the associated distribution with the staircase mechanism can be regarded as an improved version of (SID-VI). By properly formalizing this fact, we could not only introduce the concept of smooth sensitivity into the staircase mechanism, but also further improve the aforementioned smooth indistinguishable distributions. 

\section{Advancement of Staircase Mechanism}

In this section, we first reinterpret the staircase mechanism via the smooth indistinguishable framework and propose an advanced mechanism that introduces the concept of smooth sensitivity. Then, based on the observations, we refine the smooth indistinguishable distributions in Section 4 and construct improved distributions.

\subsection{Advanced Staircase Mechanism using Smooth Indistinguishable Framework}

\subsubsection{One-dimensional Case}

First, we consider the case of $d=1$. In this case, the staircase mechanism $M_{SM}$ can be implemented by $M_{SM}(x) = f(x) + GS_f \cdot Z$, where $Z$ is derived from the distribution $h$ such that given $\gamma \in [0,1]$,
\begin{eqnarray}
h(z) = \begin{cases}
    a(\gamma) \cdot e^{-k\epsilon} \ \ \ \ \ \ \ (|z| \in [k, k+\gamma))\\
    a(\gamma) \cdot e^{-(k+1)\epsilon} \ \ (|z| \in [k+\gamma, k+1))
\end{cases} \nonumber
\end{eqnarray}
for $k \in \mathbb{N}$. Here, this $h$ is identical to the $(\epsilon,0)$-smooth indistinguishable distribution constructed based on the function $g$ in the range $0 \leq z < 1$ such that 
\begin{eqnarray}
g(z) = \begin{cases}
    1 \ \ \ \ \, (0 \leq z < \gamma)\\
    \frac{1}{e^{\epsilon}} \ \ \ (\gamma \leq z < 1)
\end{cases}. \nonumber
\end{eqnarray}
In other words, we realize that the staircase mechanism can be interpreted and constructed within the smooth indistinguishable framework. Then, the expected noise amount $\mathbb{E}[|Z|]$ is computed by
\begin{eqnarray}
\frac{1}{e^{\epsilon}-1} + \frac{\int_0^1 z \cdot g(z) \mathrm{d}z}{\int_0^1 g(z) \mathrm{d}z} = \frac{1}{2(e^{\epsilon}-1)} + \frac{1}{2} \cdot \gamma + \frac{1}{2(e^{\epsilon}-1)} \cdot \frac{e^{\epsilon}}{(e^{\epsilon}-1) \cdot \gamma +1}, \nonumber
\end{eqnarray}
and this value is minimized when $\gamma = \frac{1}{e^{\frac{\epsilon}{2}}+1}$, which is indeed consistent with the result of the existing study \cite{23}.

\begin{figure}[htbt]
  \centering{
  \hspace{-0.6cm}\includegraphics[width=8.0cm]{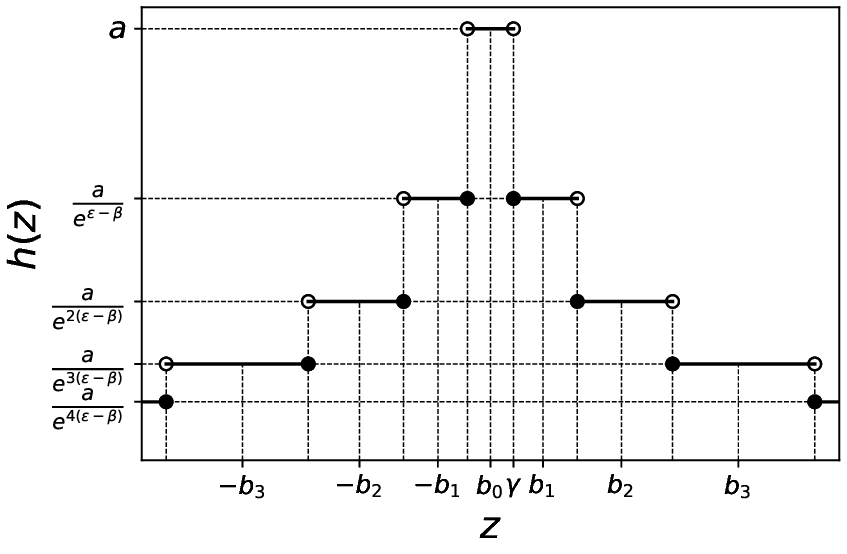}}
  \vspace{-0.2cm}
  \caption{Image diagram of the $(\epsilon,\beta)$-smooth indistinguishable distribution for the advanced staircase mechanism.}
  \label{fig51}
\end{figure}

The aforementioned discussion can be applied to the case where $\beta > 0$, enabling the incorporation of the concept of smooth sensitivity. Specifically, the advanced staircase mechanism using a smooth indistinguishable distribution $M_{SM\mathchar`-SID}$ can be defined as $M_{SM\mathchar`-SID}(x) = f(x) + S(x) \cdot Z$, where $S$ is a $\beta$-smooth upper bound and $Z$ is derived from the $(\epsilon,\beta)$-smooth indistinguishable distribution based on $g$ such that given $\gamma \in [0,e^{\beta}]$,
\begin{eqnarray}
g(z) = \begin{cases}
    1 \ \ \ \ \ \ \, (0 \leq z < \gamma)\\
    \frac{1}{e^{\epsilon-\beta}} \ \ (\gamma \leq z < e^{\beta})
\end{cases}. \nonumber
\end{eqnarray}
In this case, $\mathbb{E}[|Z|]$ is $\frac{1}{e^{\epsilon-3\beta}-1} + \frac{e^{\epsilon-2\beta}-1}{e^{\epsilon-3\beta}-1} \cdot \frac{1}{e^{\beta}} \cdot \frac{\int_0^{e^{\beta}} z \cdot g(z) \mathrm{d}z}{\int_0^{e^{\beta}} g(z) \mathrm{d}z}$ and minimized when $\gamma = \frac{e^{\beta}}{e^{\frac{\epsilon-\beta}{2}}+1}$. (This also holds when $\beta = 0$.) For clarity, the constructed $(\epsilon,\beta)$-smooth indistinguishable distribution is shown in Figure \ref{fig51}.

\subsubsection{Multi-dimensional Case}

Next, we generalize the discussion in Section 5.1.1 to consider the case of multi-dimensional distributions. As in the one-dimensional case, the staircase mechanism $M_{SM}$ can be implemented by $M_{SM}(x) = f(x) + GS_f \cdot Z$, where $Z$ is derived from the $d$-dimensional distribution $h$ such that given $\gamma \in [0,1]$,
\begin{eqnarray}
h(z) = \begin{cases}
    a(\gamma) \cdot e^{-k\epsilon} \ \ \ \ \ \ \ (\|z\|_1 \in [k, k+\gamma))\\
    a(\gamma) \cdot e^{-(k+1)\epsilon} \ \ (\|z\|_1 \in [k+\gamma, k+1))
\end{cases} \nonumber
\end{eqnarray}
for $k \in \mathbb{N}$. Based on this, the advanced staircase mechanism using a smooth indistinguishable distribution $M_{SM\mathchar`-SID}$ for this case can be defined as $M_{SM\mathchar`-SID}(x) = f(x) + S(x) \cdot Z$, where $S$ is a $\beta$-smooth upper bound and $Z$ is derived from the $d$-dimensional $(\epsilon,\beta)$-smooth indistinguishable distribution based on $g$ such that given $\gamma \in [0,e^{\beta}]$,
\begin{eqnarray}
g(z) = \begin{cases}
    1 \ \ \ \ \ \ \ \ (0 \leq \|z\|_1 < \gamma)\\
    \frac{1}{e^{\epsilon - \beta \cdot d}} \ \ (\gamma \leq \|z\| < e^{\beta})
\end{cases}. \nonumber
\end{eqnarray}

In this case, when minimizing the expected noise amount $\mathbb{E}[\|Z\|_1]$, the value of $\gamma$ should be set to the following $\gamma^*$:
\begin{eqnarray}
\gamma^* = \argmin_{\gamma \in [0,e^{\beta}]} \frac{\sum_{k=0}^{\infty} \left( \frac{1}{e^{(\epsilon - \beta \cdot d) \cdot k}} \cdot Y_k \right)}{\sum_{k=0}^{\infty} \left( \frac{1}{e^{(\epsilon - \beta \cdot d) \cdot k}} \cdot X_k \right)}, \nonumber
\end{eqnarray}
where $X_k$ and $Y_k$ are
\begin{eqnarray}
\hspace{-0.3cm} && \hspace{-0.3cm} \int_0^{b_{k}+\gamma \cdot e^{\beta \cdot k}} \cdots \int_{\max(0,b_k-z_1-\cdots-z_{d-1})}^{b_{k}+\gamma \cdot e^{\beta \cdot k} -z_1-\cdots-z_{d-1}} 1 \, \mathrm{d}z_d \cdots \mathrm{d}z_1 \nonumber\\
\hspace{-0.3cm} &+& \hspace{-0.3cm} \int_0^{b_{k+1}} \cdots \int_{\max(0,b_k+\gamma \cdot e^{\beta \cdot k}-z_1-\cdots-z_{d-1})}^{b_{k+1}-z_1-\cdots-z_{d-1}} \frac{1}{e^{\epsilon-\beta \cdot d}} \, \mathrm{d}z_d \cdots \mathrm{d}z_1 \nonumber
\end{eqnarray}
and
\begin{eqnarray}
\hspace{-0.3cm} && \hspace{-0.3cm} \int_0^{b_{k}+\gamma \cdot e^{\beta \cdot k}} \cdots \int_{\max(0,b_k-z_1-\cdots-z_{d-1})}^{b_{k}+\gamma \cdot e^{\beta \cdot k} -z_1-\cdots-z_{d-1}} \|z\|_1 \, \mathrm{d}z_d \cdots \mathrm{d}z_1 \nonumber\\
\hspace{-0.3cm} &+& \hspace{-0.3cm} \int_0^{b_{k+1}} \cdots \int_{\max(0,b_k+\gamma \cdot e^{\beta \cdot k}-z_1-\cdots-z_{d-1})}^{b_{k+1}-z_1-\cdots-z_{d-1}} \frac{\|z\|_1}{e^{\epsilon-\beta \cdot d}} \, \mathrm{d}z_d \cdots \mathrm{d}z_1, \nonumber
\end{eqnarray}
respectively.\\

Notably, the distribution in the advanced staircase mechanism can be viewed as one that introduces a (low) plateau in the range $\gamma \leq z < e^{\beta}$ into a smooth indistinguishable distribution with $g(z) = 1$ $(0 \leq z < e^{\beta})$. A major limitation to this is that the value of $\epsilon'$ is set as $\epsilon-\beta \cdot d$ (the default value). That implies, when $\beta > 0$, we could further reduce the expected noise amount by using other smooth indistinguishable distributions that allow for a larger $\epsilon'$. Therefore, in the following part, we propose improved versions of the distributions presented in Section 4.3 based on the aforementioned observations; subsequently, in Section 5.3, we experimentally discuss the utility while comparing them with the advanced staircase mechanism.

\subsection{Improved Smooth Indistinguishable Distributions}

\begin{figure*}[htbt]
  \centering
  (P-SID-I) \ \ \ \ \ \ \ \ \ \ \ \ \ \ \ \ \ \ \ \ \ \ \ \ \ \ \ \ \ \ (P-SID-II) \ \ \ \ \ \ \ \ \ \ \ \ \ \ \ \ \ \ \ \ \ \ \ \ \ \ \ \ \ \ (P-SID-III) \ \ \ \ \ \ \ \ \ \ \ \ \ \ \ \ \ \ \ \ \ \ \ \ \ \ \ \ \ \ \\
  \includegraphics[width=4.5cm]{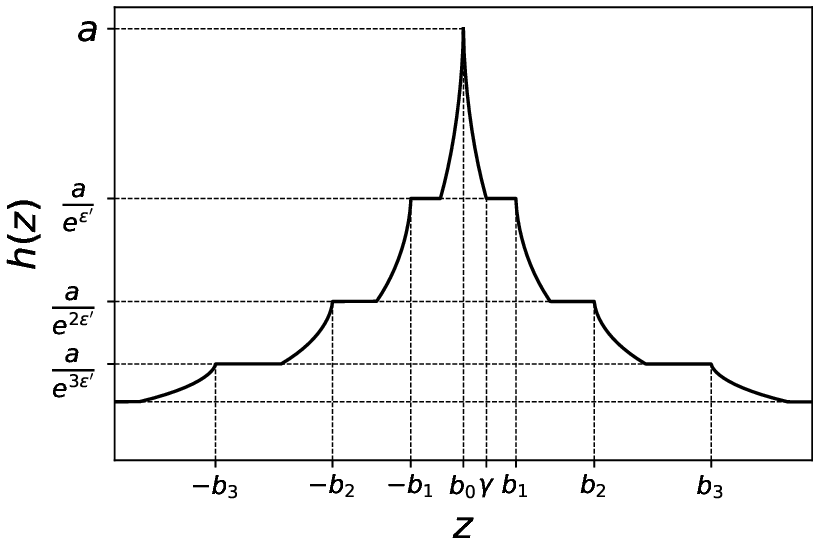} \ \ \includegraphics[width=4.5cm]{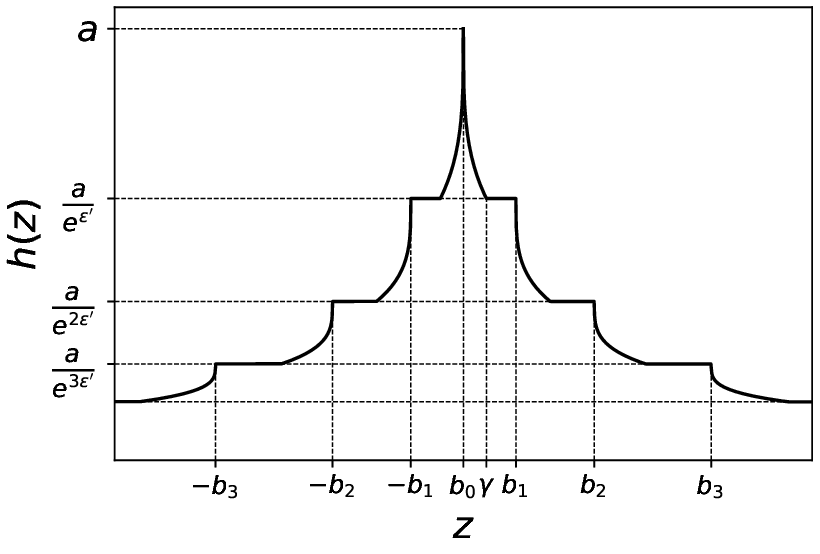} \ \ \includegraphics[width=4.5cm]{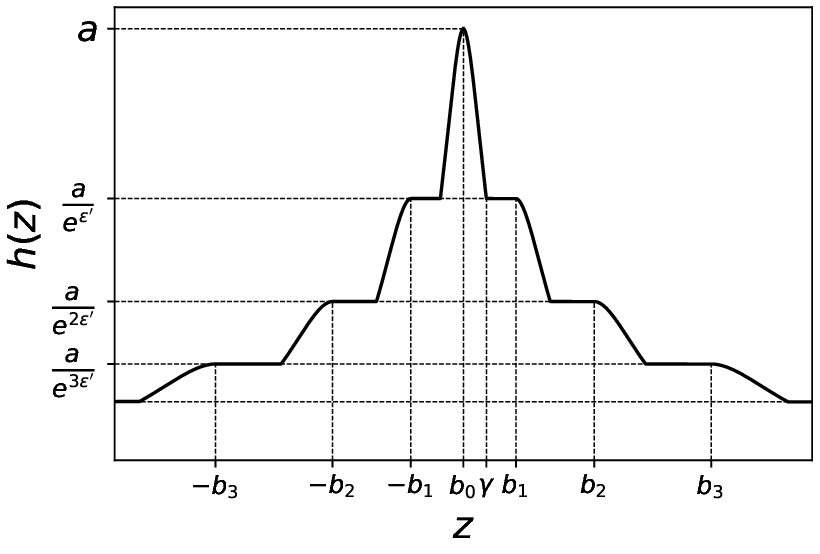} \ \ \\
  (P-SID-IV) \ \ \ \ \ \ \ \ \ \ \ \ \ \ \ \ \ \ \ \ \ \ \ \ \ \ \ \ \ \ (P-SID-V) \ \ \ \ \ \ \ \ \ \ \ \ \ \ \ \ \ \ \ \ \ \ \ \ \ \ \ \ \ \ \\
  \includegraphics[width=4.5cm]{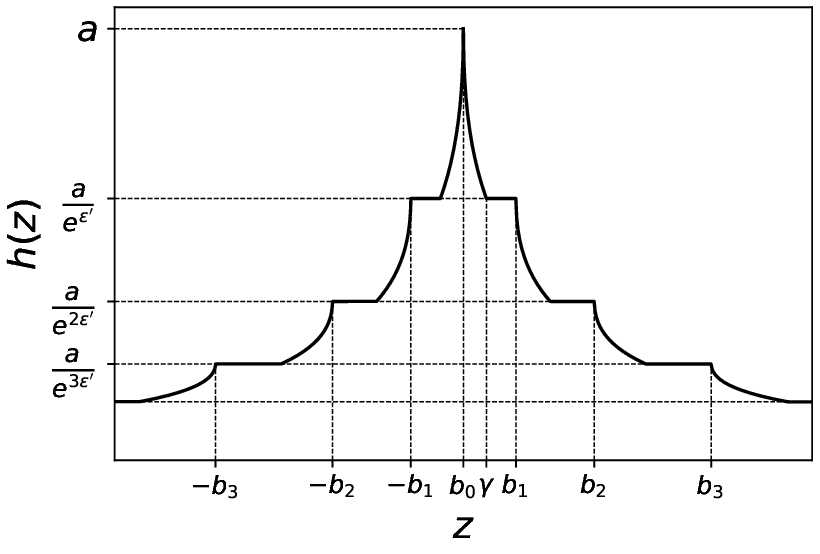} \ \
  \includegraphics[width=4.5cm]{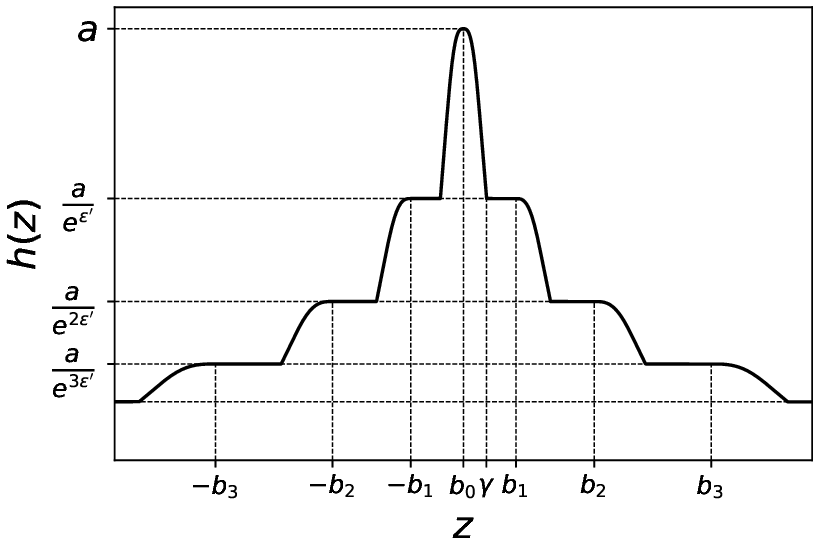} \ \ 
  \vspace{-0.2cm}
  \caption{Image diagrams of improved $(\epsilon,\beta)$-smooth indistinguishable distributions with plateau. Note that the values of $a$, $\epsilon'$, and $\gamma$ are case-specific.}
  \label{fig53}
\end{figure*}

The smooth indistinguishable distributions discussed in Section 4.3 are those based on basic representative functions from (SID-I) to (SID-VI). Given that (SID-I) through (SID-V) yield significant higher accuracy than (SID-VI) (particularly when $\beta$ is large) and that the advanced staircase mechanism is a version of (SID-VI) with a low plateau, we could further reduce the noise amount by introducing a plateau for the (SID-I) through (SID-V) cases as well. Specifically, we define improved smooth indistinguishable distributions with plateau as those based on $g$ such that given $\gamma \in [0,e^{\beta}]$,
\begin{eqnarray}
g(z) = \begin{cases}
    g'(\|z\|_1) \ \ (0 \leq \|z\|_1 < \gamma)\\
    \frac{1}{e^{\epsilon'}} \ \ \ \ \ \ \ \ \, (\gamma \leq \|z\|_1 < e^{\beta})
\end{cases}, \nonumber
\end{eqnarray}
where $g'(z)$ are (P-SID-I) $\exp\left( -\frac{\epsilon'}{\gamma^r} \cdot z^r \right)$, (P-SID-II) $-\frac{e^{\epsilon'} - 1}{e^{\epsilon'} \cdot \gamma^r} \cdot z^r + 1$, (P-SID-III) $\frac{\gamma^r}{(e^{\epsilon'} - 1) \cdot z^r + \gamma^r}$, (P-SID-IV) $-\frac{e^{\epsilon'} - 1}{e^{\epsilon'} \cdot \ln(\gamma^r + 1)}\cdot \ln(z^r+1) + 1$, and (P-SID-V) $\frac{\ln(\gamma^r + 1)}{(e^{\epsilon'} - 1) \cdot \ln(z^r + 1) + \ln(\gamma^r + 1)}$. Figure \ref{fig53} represents image diagrams of the constructed distributions (when $d = 1$). 

Naturally, it is also possible to employ other functions $g'$, and establishing the ``optimal'' $g'$ given $\epsilon$ and $\beta$ remains an important task for future research. 
\vspace{0.2cm}
\subsection{Comparison of Expected Noise Amount}

As in Section 4.3, we compare the expected noise amount among the staircase mechanism (SM), the (SID-I) through (SID-VI) cases, the advanced staircase mechanism (SM-SID), and the (P-SID-I) through (P-SID-V) cases.

\subsubsection{One-dimensional Case}

We first discuss the one-dimensional case. For the sake of straightforward discussion, the same value of $r$ was used for both the distribution with a plateau and the original one. The results when $\epsilon = 6$ are shown in Table \ref{table51}.

\begin{table}[htbt]
    \centering
    \caption{Values of $\mathbb{E}\left[ \frac{|M(x) - f(x)|}{S(x)} \right]$ when $\epsilon = 6$.}
    \vspace{-0.2cm}
    \begin{tabular}{c||c|c|c|c|c|c|c}
        \multirow{2}{*}{$\epsilon = 6$} & \multicolumn{7}{c}{$\beta$} \\ \cline{2-8}
        & 0 & 0.48 & 0.96 & 1.44 & 1.92 & 2.40 & 2.88 \\ \hline
       SM & \textbf{0.0499} & \ding{56} & \ding{56} & \ding{56} & \ding{56} & \ding{56} & \ding{56} \\
       SID-I & 0.146 & 0.238 & 0.395 & 0.671 & 1.21 & 2.63 & 15.1 \\
       SID-II & 0.270 & 0.440 & 0.723 & 1.21 & 2.16 & 4.53 & 25.0 \\ 
       SID-III & 0.100 & 0.165 & 0.276 & 0.474 & 0.873 & 1.93 & 11.5 \\
       SID-IV & 0.267 & 0.436 & 0.716 & 1.20 & 2.14 & 4.49 & 24.8 \\
       SID-V & 0.0940 & 0.146 & 0.226 & 0.355 & 0.606 & 1.82 & \ding{56} \\ 
       SID-VI & 0.502 & 0.822 & 1.39 & 2.71 & 17.8 & \ding{56}  & \ding{56} \\ \hdashline
       SM-SID & \textbf{0.0499} & \textbf{0.107} & 0.246 & 0.689 & 6.94 & \ding{56} & \ding{56} \\
       P-SID-I & 0.0929 & 0.191 & 0.274 & 0.443 & 0.815 & 1.82 & 10.9 \\
       P-SID-II & 0.124 & 0.252 & 0.383 & 0.581 & 1.05 & 2.30 & 13.4 \\
       P-SID-III & 0.0758 & 0.145 & 0.223 & 0.370 & 0.687 & \textbf{1.56} & \textbf{9.54} \\
       P-SID-IV & 0.117 & 0.236 & 0.368 & 0.542 & 0.970 & 2.12 & 12.4 \\
       P-SID-V & 0.0731 & 0.138 & \textbf{0.207} & \textbf{0.328} & \textbf{0.595} & 1.82 & \ding{56} \\
    \end{tabular}
    \label{table51}
\end{table}

First, (SM-SID) enables the employment of the SM concept also when $\beta > 0$ (smooth sensitivity-based cases), and, particularly when $\beta$ was small, it achieved the lowest noise amount among the comparison mechanisms. However, when $\beta$ increases, the noise amount rises sharply because $\epsilon'$ is set to $\epsilon-\beta$. In contrast, in the other cases where $\epsilon'$ can be larger, the range of possible $\beta$ values expands, which could provide higher accuracy than (SM-SID). Notably, the addition of a plateau significantly reduced the noise amount, with (P-SID-III) and (P-SID-V) demonstrating the highest accuracy. The fact that (SID-V) and (P-SID-V) performed identically when $\beta$ was large is likely because the effect of introducing a plateau was outweighed by that of the resulting decrease in the value of $\epsilon'$. Similar results were obtained for other $\beta$ and $\epsilon$ values, which can be found on the GitHub page. Incidentally, as $\beta$ increases, $S(x)$ often decreases exponentially. In contexts such as genomic statistical analysis where $S(x) << GS_f$ holds for most inputs $x$, it would be beneficial to increase $\beta$ while the value of $\mathbb{E}\left[ |M(x) - f(x)| \right]$ decreases. Considering each specific context in practice will be a future step.

\subsubsection{Multi-dimensional Case}

Further, we discuss the multi-dimensional case. Herein, we considered $d = 2$ and $\epsilon = 12$ case and compared the values of $\mathbb{E}\left[ \frac{||M(x) - f(x)||_1}{S(x)} \right]$. Table \ref{table52} shows the results.

\begin{table}[htbt]
    \centering
    \caption{Values of $\mathbb{E}\left[ \frac{||M(x) - f(x)||_1}{S(x)} \right]$ when $d = 2$ and $\epsilon = 12$.}
    \vspace{-0.2cm}
    \begin{tabular}{c||c|c|c|c|c|c|c}
        \multirow{2}{*}{$\epsilon = 12$} & \multicolumn{7}{c}{$\beta$} \\ \cline{2-8}
        & 0 & 0.48 & 0.96 & 1.44 & 1.92 & 2.40 & 2.88 \\ \hline
       SM & \textbf{0.0233} & \ding{56} & \ding{56} & \ding{56} & \ding{56} & \ding{56} & \ding{56} \\
       SID-I & 0.136 & 0.219 & 0.355 & 0.575 & 0.935 & 1.54 & 2.61 \\
       SID-II & 0.445 & 0.720 & 1.16 & 1.88 & 3.05 & 5.00 & 8.73 \\ 
       SID-III & 0.0598 & 0.0969 & 0.157 & 0.257 & 0.422 & 0.709 & 1.25 \\
       SID-IV & 0.445 & 0.720 & 1.16 & 1.88 & 3.05 & 4.99 & 8.71 \\
       SID-V & 0.0554 & 0.0794 & \textbf{0.117} & 0.192 & 0.395 & 1.48 & \ding{56} \\ 
       SID-VI & 0.667 & 1.08 & 1.74 & 2.85 & 5.14 & \ding{56}  & \ding{56} \\ \hdashline
       SM-SID & \textbf{0.0223} & \textbf{0.0532} & 0.125 & 0.322 & 1.07 & \ding{56} & \ding{56} \\
       P-SID-I & 0.0652 & 0.163 & 0.206 & 0.289 & 0.464 & 0.779 & 1.38 \\
       P-SID-II & 0.114 & 0.250 & 0.466 & 0.534 & 0.784 & 1.25 & 2.05 \\
       P-SID-III & 0.0403 & 0.0838 & 0.121 & \textbf{0.183} & \textbf{0.297} & \textbf{0.513} & \textbf{0.948} \\
       P-SID-IV & 0.108 & 0.236 & 0.508 & 0.520 & 0.740 & 1.18 & 2.08 \\
       P-SID-V & 0.0394 & 0.0792 & \textbf{0.117} & 0.192 & 0.395 & 1.48 & \ding{56} \\
    \end{tabular}
    \label{table52}
\end{table}

As with the results in Table \ref{table51}, the lowest noise amount was achieved by (SM-SID) when $\beta$ was close to $0$, and by (P-SID-V) or (P-SID-III) as $\beta$ increased. Although the plateau effect was small compared to the $d = 1$ case, it might be worth considering. Additional results for other $\epsilon$ cases are also provided on the GitHub page. In particular, the benefits of adding a plateau were more pronounced as $\epsilon$ increased. 

\subsection{Summary}

In this section, we first advanced the staircase mechanism using the smooth indistinguishable framework to enable the addition of tailored noise for each input dataset. Furthermore, based on the observations, we proposed improved smooth indistinguishable distributions that introduce a plateau into those presented in Section 4.3. Promising future directions include the following:
\begin{enumerate}
    \item[a)] Theoretically investigating the ``optimality'' of the distributions and methods for determining $g'$;
    \item[b)] Applying the proposed mechanisms to specific contexts such as genomic statistical analysis and deep learning;
    \item[c)] Developing an enhanced and relaxed family of smooth indistinguishable distributions.
\end{enumerate}

\section{Conclusion}

In this study, we first proposed a novel family of $(\epsilon, \beta)$-smooth indistinguishable distributions that enables the unified and more flexible constructions of global sensitivity- and smooth sensitivity-based mechanisms. We then advanced the staircase mechanism using the proposed smooth indistinguishable framework. Overall, this study could serve as a key step toward the free construction of $\epsilon$-differentially private mechanisms and the exploration of the ``optimal'' mechanisms for each scenario.

In particular, the next direction is to extend the PolyPlace distribution so that it can be used in multi-dimensional cases, while also proposing even more amusing distributions and mechanisms using the smooth indistinguishable framework. Specifically, we plan to tighten the privacy guarantees, construct advanced distributions that build upon them, and provide a broader family of probability distributions for differentially private mechanisms. 

\bibliographystyle{plain}
\bibliography{mybibliography}

\end{document}